\documentclass[aps,reprint,amsmath,amssymb,nofootinbib,floatfix]{revtex4-2}
\usepackage{graphicx,bm,xcolor}
\definecolor{link}{RGB}{11,84,105}
\usepackage[colorlinks=true,allcolors=link,bookmarksnumbered=true]{hyperref}
\hypersetup{pdfauthor={Sanghoon Kim},pdftitle={Lattice criteria for negative transverse charge in the doubly charmed Omega baryon}}
\newcommand{\om}{\Omega_{cc}^{+}}
\newcommand{\xiq}{\Xi_{cc}}

\newcommand{\gev}{\,\mathrm{GeV}^2}
\newcommand{\fm}{\,\mathrm{fm}}
\newcommand{\dd}{\mathrm d}
\newcommand{\qm}{Q_-}

\newcommand{\cutCl}{0.09375}
\newcommand{\cutTs}{0.04261}
\newcommand{\Xcrit}{\mathcal X_\star}
\begin{document}
\title{Lattice criteria for negative transverse charge in the \texorpdfstring{$\Omega_{cc}^{+}$}{doubly charmed Omega baryon}}
\author{Sanghoon Kim}
\email{ksh94@gknu.ac.kr}
\affiliation{Department of Computer Education, Gyeongkuk National University, Andong 36729, South Korea}
\setlength{\textfloatsep}{10pt plus 2pt minus 2pt}
\setlength{\dbltextfloatsep}{10pt plus 2pt minus 2pt}
\setlength{\floatsep}{9pt plus 2pt minus 2pt}
\setlength{\dblfloatsep}{9pt plus 2pt minus 2pt}
\begin{abstract}
At a source-sink separation of $1.09\fm$, all eleven insertion times in a lattice calculation of the $\om$ give a negative weighted transverse charge for the connected current. Reversing the sign on the Clover grid requires a shift of about $0.012$ at some insertion, comparable to differences between plateau and two-state estimates for the nucleon. For nonnegative unit flavor densities, two Dirac samples and the strange transverse second moment give a sufficient condition for negative charge somewhere in $0.30<b<1.65\fm$. We construct two six-level models with conserved transition vertices that fall on opposite sides of this threshold while predicting identical two-point functions, static inputs and 154 finite-time ratios on each grid. With a specified strange form factor and reference moments, we bound the minimum charm spectral variation needed to lose the Clover guarantee to within one percent. Even exact elastic samples allow either local sign throughout $0.90$--$1.10\fm$ in the dispersive class with unrestricted variation.
\end{abstract}
\maketitle
\fontsize{9.8}{11.1}\selectfont
\setlength{\abovedisplayskip}{4pt plus 2pt minus 1pt}
\setlength{\belowdisplayskip}{4pt plus 2pt minus 1pt}
\setlength{\abovedisplayshortskip}{0pt plus 2pt}
\setlength{\belowdisplayshortskip}{3pt plus 2pt minus 1pt}
\setlength{\jot}{2pt}

\section{Introduction}
If the two charm quarks in the $\om=scc$ form a compact pair, the negatively charged strange quark may dominate the transverse density near $1\fm$. Spectroscopy~\cite{Barabanov2021} and singly charmed baryon production~\cite{Yun2024Diquarks} probe diquark correlations, while the LHCb observation~\cite{LHCbomega} fixes the $\om$ mass. Lattice calculations~\cite{Can14,Can15,Can21,uspinB} and chiral analyses~\cite{uspinBlin} probe its electromagnetic structure. In the lattice calculation of Ref.~\cite{uspinB}, the strange electric mean-square radius is more than three times the single-charm value. The sign of the charge density tests how these two length scales enter a local observable.

Excited states and limited momentum coverage affect this inference in different ways. Varying the source-sink separation or the interpolating operators probes the difference between a plateau and the elastic matrix element~\cite{PPAlexandrou12,PPLin18,audOttnad}. Even with the elastic matrix elements in hand, seven momenta determine only certain spatial averages. Table~\ref{tab:plan} gives the measurements needed to establish a sign at each stage for the connected current. The physical electromagnetic density also includes disconnected contributions. In Sec.~\ref{sec:identical} we isolate the loss of information at one separation by varying the elastic and transition currents together while keeping every predicted ratio fixed.

\begin{table*}[!tbp]
\caption{Measurements of the connected charge on the Clover grid. We allow one displayed half-width per input and use the reference moments in Table~\ref{tab:inputs} for the radial and flavor tests. The first two rows distinguish the sign of a broad average from its spatial localization.}
\label{tab:plan}
\begin{ruledtabular}
\begin{tabular}{p{.162\textwidth}p{.254\textwidth}p{.213\textwidth}p{.285\textwidth}}
Observable & Requirement for reversal & Comparison & Proposed measurement\\ \hline
Weighted charge & A shift of $0.01177$ in $D$ at some insertion and more than $\cutCl$ in $8D$ at the midpoint & Median shift $0.094$ in $8D$ for one set of nucleon two-state analyses & Upper limit on $\Delta_8-4\Delta_2$, or an upper bound from two-point functions and transition strengths\\[2pt]
Charge in an annulus & Extra $0.00832$ per shell to remove all negative charge from the open annulus at one bar & A pure slope still permits localization with three shells & Lower limit on $\mathcal X$ from $f_3,f_8,B_S$. Add $f_2$ for the optimal tolerance\\[2pt]
Charm contribution & $C_8\ge .65545$ if $B_C\le B_C^{\rm ref}$ and $S_2,S_8$ lie within $.010$ of their references & Reference $C_8=.62319$. A $.003\fm^2$ increase in the charm moment cap erodes most of the margin & Joint test of $C_8$, the charm second moment and the strange combination $D_S$\\[2pt]
Density at $1\fm$ & $\rho(1\fm)\ge0$ needs $V_f\simeq22.56$ or more at one bar in the spectral class & Selected nucleon poles alone give lower bounds of order 10 & Independent constraint on the spectral strength below the baryon pair threshold
\end{tabular}
\end{ruledtabular}
\end{table*}

In a light-front frame the transverse charge density is the two-dimensional Fourier transform of the Dirac form factor~\cite{LFBurkardt,tpBurkardt,LFMiller,tpMiller}. For each full flavor current this form factor is the first moment of a generalized parton distribution at zero skewness~\cite{PPKroll05,PPConstantinou21}. Exclusive reactions~\cite{PPDiehl23} and lattice studies of spin dependence~\cite{PPBrommel08} and momentum fractions~\cite{PPLin25} can resolve more of that distribution. For the first moment alone, the practical issue in lattice imaging~\cite{DeltaLat} is how finite momentum coverage~\cite{tpVenkat} limits what one can infer about the periphery~\cite{MSW,Periphery,Granados}.

We extend a three-point Fourier positivity test~\cite{tpBochner,tpSchoenberg}, related to determinant constraints on radial transforms and QCD dipole models~\cite{GP16,GPdip}, to a signed charge measured at finite Euclidean time. Projecting the lattice ratios directly lets us test the sign without modeling the electromagnetic transition amplitudes~\cite{PPCapstick00} or the bound-state current~\cite{Eichmann,PPCloet14,BaekLF}.

We take Clover as the primary analysis and use Tsukuba only as a cross-check on the same ensemble. Write $f_i$ for the ground-state Dirac sample on shell $i$, $\Delta_i$ for its difference from the midpoint estimate and $B_S$ for the strange transverse second moment. The first two tests below address the same weighted charge, $D_0=(3-4f_2+f_8)/8$.
\begin{enumerate}
\item An upper limit on $\Delta_8-4\Delta_2$ below $\cutCl$ suffices for $D_0<0$. The corresponding limit for Tsukuba is $\cutTs$.
\item Bounds $b_i$ on $|\Delta_i|$ from two-point functions and current norms suffice if $4b_2+b_8$ lies below the same threshold [Eq.~\eqref{eq:midnorm}].
\item For nonnegative unit flavor distributions, a lower limit on $\mathcal X=1.0549 f_3-.4400 f_8-.043 B_S/\mathrm{fm}^2$ above $\Xcrit=0.6203+0.0055/3$ implies negative charge somewhere in $0.30<b<1.65\fm$.
\end{enumerate}

\section{Current, data and observables}
\label{sec:defs}
\subsection{Projection of the lattice ratios}
Table~\ref{tab:notation} summarizes the notation. We use $t=Q^2\ge0$, $h=\hbar c=.1973269804$ GeV fm and $\tau=t/(4M^2)$. Let $S,C$ denote the connected unit-charge strange and single-charm Dirac functions, respectively. For $A\in\{S,C\}$ write $A_i=A(t_i)$. In the spin-$1/2$ convention~\cite{PPPerdrisat07},
\begin{align}
 f&=(4C-S)/3,\quad S(0)=C(0)=1,\nonumber\\
 G_E^A&=(1+\tau) A-\tau G_M^A .
 \label{eq:current}
\end{align}
For the unit radial measure $\dd\mu_A=2\pi b\rho_A(b)\dd b$, allowing also singular parts,
\begin{align}
 A(t)&=\int J_0(b\sqrt t/h)\,\dd\mu_A(b),\nonumber\\
 B_A&=\int b^2\dd\mu_A=-4h^2 A'(0)\nonumber\\
    &=\tfrac23 R_E^A+h^2(1-g_A)/M^2 .
 \label{eq:moment}
\end{align}
Here $R_E^A=-6h^2(G_E^A)'(0)$ is a mean square and $g_A=G_M^A(0)$. Thus converting an electric slope~\cite{PPPeset21} requires a magnetic normalization. The total measure is $\mu=(4\mu_C-\mu_S)/3$, with density $\rho$ in units of $e$ per area. We write $\qm(U)=\mu^-(U)$ for its negative mass in a set $U$ and $Q_w=\int w\,\dd\mu$ for a weighted charge.

\begin{table}[!tbp]
\caption{Unit-charge inputs from Tables II and III of Ref.~\cite{uspinB}. Both radii and $B_A$ are in $\mathrm{fm}^2$. Only the charm magnetic normalization and its error are halved. The last column uses Eq.~\eqref{eq:moment}.}
\label{tab:inputs}
\begin{ruledtabular}
\small
\setlength{\tabcolsep}{3pt}
\begin{tabular}{llrrrr}
Action&$A$&$R_E$&$R_M$&$g_A$&$B_A^{\rm ref}$\\\hline
Clover&$S$&.281(8)&.382(3)&$-1.653(78)$&.19477\\
Clover&$C$&.087(2)&.079(2)&.8635(400)&.05838\\
Tsukuba&$S$&.296(9)&.389(2)&$-1.659(83)$&.20482\\
Tsukuba&$C$&.091(2)&.091(3)&.912(45)&.06091
\end{tabular}
\end{ruledtabular}
\end{table}

The two charm actions in Ref.~\cite{uspinB} share a PACS-CS ensemble~\cite{uspinPACS}, a Clover strange quark and a source-sink distance of $12a_{\rm lat}\simeq1.09\fm$. We take $M=3.726$ GeV (Clover) and $3.720$ GeV (Tsukuba). With $a_{\rm lat}^{-1}=2.176$ GeV, $L=32a_{\rm lat}$ and $m_\pi\simeq156$ MeV, $m_\pi L\simeq2.3$ in natural units. The seven squared momentum labels are $i=1,2,3,4,5,6,8$ in units of $(2\pi/L)^2$. The Tsukuba magnetic form factors lack a spatial-current renormalization factor~\cite{uspinB}. We retain the published values for the cross-check, which has a much smaller margin for a sign determination.

Let $E_i,G_i$ be the electric and magnetic centers and $e_i,d_i$ their displayed half-widths. The projection of their rectangle is $y_i\pm u_i$ with
\begin{align}
 y_i&=(E_i+\tau_iG_i)/(1+\tau_i),\nonumber\\
 u_i&=(e_i+\tau_i d_i)/(1+\tau_i).
 \label{eq:projection}
\end{align}
We project the plateau fits and the ratios at each common insertion $j=1,\ldots,11$ (Appendix~\ref{app:inputs}). Unless specified otherwise, we treat the displayed half-widths as deterministic tolerances without assigning joint coverage. The examples test consistency with these intervals and carry no likelihood. A continuum density interpretation requires ground-state isolation, current matching and control of finite-volume and cutoff effects.

Table~\ref{tab:inputs} provides additional information in the form of dipole fits. We keep the reference functions
\begin{align}
 {\cal D}_R(t)&=(1+tR/(12h^2))^{-2},\nonumber\\
 A^{\rm ref}(t)&=\frac{{\cal D}_{R_E^A}(t)+\tau g_A{\cal D}_{R_M^A}(t)}{1+\tau}
 \label{eq:dip}
\end{align}
separate from the measured totals. For example, the charge combination of the two fitted electric shapes undershoots every plotted electric center by about 8--10 bars on Clover and 4--6 on Tsukuba. Fitting each flavor separately and then combining the fits need not reproduce a fit to the total. The published data omit the individual flavor ratios and their joint fluctuations.

\begin{table*}[!tbp]
\caption{Notation for the time and spatial tests. The index $i$ labels a momentum shell, $j$ an insertion time, and $A=S,C$ a unit-charge strange or single-charm current.}
\label{tab:notation}
\begin{ruledtabular}
\small
\begin{tabular}{ll@{\hspace{6mm}}ll}
Symbol & Lattice projection & Symbol & Spatial or spectral quantity\\ \hline
$y_i,u_i$ & Plateau center and half-width in $f$ & $h$ & $\hbar c$ in GeV fm\\
$D_j,D_{\rm pl}$ & Weighted charge at time $j$ or on the plateau & $D_0,D_A$ & Ground-state total and flavor averages\\
$u_{D,j}$ & Half-width of $D_j$ & $B_A$ & Transverse second moment in $\mathrm{fm}^2$\\
$H_j$ & Minimum upward shift in $8D$ for reversal & $Q_w,\qm(U)$ & Weighted charge and negative mass in $U$\\
$\Delta_i,b_i$ & Signed correction and its absolute bound & $\mathcal X,\Xcrit$ & Linear combination and its threshold\\
$\kappa_i$ & Midpoint two-point normalization & $K$ & Upper bound on $\Delta''(t)$ in $\mathrm{GeV}^{-4}$\\
$\delta,\mathcal N$ & Gap in lattice units and absolute amplitude sum & $\Phi_b,V_F$ & Density kernel and spectral variation
\end{tabular}
\end{ruledtabular}
\end{table*}

\subsection{A broad test on the plane and in the box}
Write $k_i=\sqrt{t_i}/h$, $J_i(b)=J_0(k_i b)$, and
\begin{align}
 W_\infty(b)&=[3-4J_2(b)+J_8(b)]/8,\nonumber\\
 D_0&=Q_{W_\infty}=(3-4f_2+f_8)/8 .
 \label{eq:D}
\end{align}
Use two planar wave vectors $\bm k,\bm k'$ of length $k_2$ whose sum has length $k_8$. They exist because $k_8\le2k_2$ on both recoil-corrected grids. Then
\begin{equation}
 W_\infty=\tfrac1{16}
 \left\langle|1-2e^{i\bm k\cdot\bm b}
       +e^{i(\bm k+\bm k')\cdot\bm b}|^2\right\rangle_{\rm angle}.
\end{equation}
Expansion proves the identity and the triangle inequality gives $0\le W_\infty\le1$. Thus $D_0<0$ implies a negative mass of at least $-D_0$. The weight tends to $3/8$ at infinity.

There is also a periodic interpretation if the inputs are real, equally weighted cubic shell means. Average $[1-\cos(2\pi\bm n\cdot\bm x/L)]^2/4$ over directions $\bm n$ on shell 2. Doubling each vector covers shell 8 with equal weights. Expansion gives the same combination even on the discrete sites. This finite-volume test needs no radial coordinate on the periodic box.
\section{From a plateau to the ground state}
\label{sec:reverse}
\subsection{A one-sided target}
At insertion $j$ write $D_j$ for Eq.~\eqref{eq:D} evaluated at the centers and $u_{D,j}=(4u_{2j}+u_{8j})/8$ for its half-width. Define $D_{\rm pl},u_{D,\rm pl}$ analogously for the plateaus. At a given insertion or on the plateau let $f_i^{\rm eff}$ be an allowed projection and $\Delta_i=f_i-f_i^{\rm eff}$. The distance to a reversal from the most favorable corner is
\begin{align}
 H_j&=-8(D_j+u_{D,j}),\nonumber\\
 D_0\ge0&\quad\Longrightarrow\quad\Delta_8-4\Delta_2\ge H_j .
 \label{eq:H}
\end{align}
The same definition gives $H_{\rm pl}$ for the plateau. At the midpoint $H_6>\cutCl$ for Clover and $H_6>\cutTs$ for Tsukuba. We round both limits down so an upper bound below either quoted value suffices on its grid. With matched data, form $8D^{\rm eff}_6+\Delta_8-4\Delta_2$ on each resample and test whether its upper limit is negative. This preserves the covariance between the midpoint and its correction.
\begin{table}[!tbp]
\caption{Minimum corrections for $D_0\ge0$. The first row uses the plateau centers. Except for this row and its half-width, entries allow one displayed half-width in every contributing input. The percentages use the adverse effective Dirac samples at the plateau edges. The last row minimizes the largest shift in $D$ across all times.}
\label{tab:correction}
\begin{ruledtabular}
\small\setlength{\tabcolsep}{2.5pt}
\begin{tabular}{lrr}
Quantity & Clover & Tsukuba\\\hline
$D_{\rm pl}$&$-.01450$&$-.01006$\\
$u_{D,\rm pl}$&.00348&.00348\\
Upward shift in $D$&.01101&.00657\\
Minimum $\max_i|\Delta_i|$&.01762&.01052\\
Shell 2 only, $-\Delta_2$&.02203 (2.25\%)&.01315 (1.37\%)\\
Shell 8 only, $\Delta_8$&.08811 (10.57\%)&.05260 (6.70\%)\\
Midpoint shift in $D$&.01172&.00533\\
All times, minimax&.01177&.00713
\end{tabular}
\end{ruledtabular}
\end{table}

Opposite shifts of equal magnitude attain the minimum $\max_i|\Delta_i|=H_j/5$. Moving only shell 2 or only shell 8 at the midpoint requires $-2.40\%$ or $+11.60\%$ on Clover, $-1.12\%$ or $+5.64\%$ on Tsukuba, relative to the adverse edges.

\begin{figure*}[!tbp]
\centering\includegraphics[width=.98\textwidth]{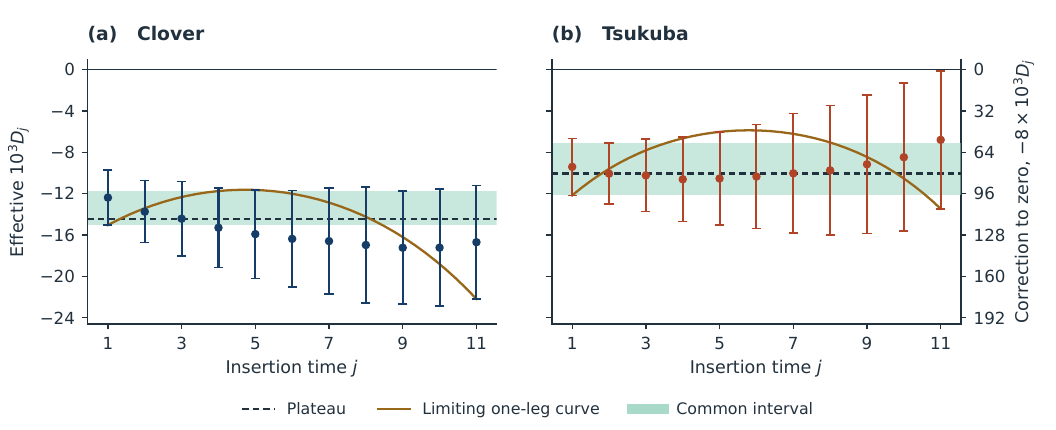}
\caption{Insertion-time projections at fixed separation. The same ordinate gives $D_j$ and the signed correction needed to reach zero, with opposite sign and a factor of eight on the right. The shaded region is common to all eleven intervals. The thin curve is the limiting same-sign one-leg solution. The dashed horizontal line uses the fitted plateau center.}
\label{fig:common}
\end{figure*}
\subsection{Minimum shift across eleven insertions}\label{sec:flat}
The intervals $I_j=[D_j-u_{D,j},D_j+u_{D,j}]$ in Fig.~\ref{fig:common} have a common intersection $I=\bigcap_j I_j$,
\begin{align}
 I_{\rm Cl}&=[-.01504,-.01177],\nonumber\\
 I_{\rm Ts}&=[-.01217,-.00713] .
 \label{eq:intersection}
\end{align}
For a ground value $g\ge0$, the least possible maximum contamination is $g-\sup I$. The upper endpoint at $j=9$ (Clover) or $j=2$ (Tsukuba) forces this shift, and setting $D^{\rm eff}_j=\sup I$ at all times attains it. If every input half-width is multiplied by $\beta$, the minimum maximum absolute shift for a nonnegative ground value is $\max(0,\max_j[-D_j-\beta u_{D,j}])$ for the scalar intervals. At $\beta=0$ the values are $.01723$ and $.01062$. At $\beta=2$ they are $.00776$ and $.00419$. The last Tsukuba point has much less leverage. Increasing all its input bars by a factor of $1.020$ would already let that point touch zero.

A constant projected value is possible even when the individual ratios are far from flat. Label the four Sachs ratios by $r=(2E,2M,8E,8M)$ and let $c_r$ be their coefficients in Eqs.~\eqref{eq:D} and \eqref{eq:projection}, including the factor $1/8$. Write $Y_{rj}\pm e_{rj}$ for their displayed values. For any $z\in I$ choose
\begin{equation}
 R_{rj}=Y_{rj}+\operatorname{sgn}(c_r)e_{rj}
                  \frac{z-D_j}{u_{D,j}} .
 \label{eq:constant}
\end{equation}
This gives $3/8+\sum_r c_rR_{rj}=z$ identically. The inverse-variance averages of the displayed centers reproduce the four plateau centers to within $2\times10^{-8}$ using $j=2$--6 for $2E$, $2$--5 for $8E$ and $2$--7 for both magnetic ratios. For Eq.~\eqref{eq:constant}, the largest plateau displacement in displayed half-widths at either endpoint of $I$ is below $.889$ for Clover and $.941$ for Tsukuba. Affinity covers the whole interval. These derived averages add no independent observations. Their widths constrain one average correlation if the weights were fixed in resampling (Appendix~\ref{app:cov}).

For uniform bounds $d_i$ on the individual shell corrections at all times, put $l_i=\max_j(y_{ij}-u_{ij})$, $r_i=\min_j(y_{ij}+u_{ij})$. Then $f_i\in[l_i-d_i,r_i+d_i]$ requires $2d_i\ge l_i-r_i$ and reversal additionally needs $4d_2+d_8\ge4l_2-r_8-3$. The minimum of $(4d_2+d_8)/8$ is $.01494$ ($.01998$) with the sign free and $.03052$ ($.02883$) for reversal on Clover (Tsukuba), using the time rectangles alone.

\subsection{A sufficient bound from correlators}\label{sec:norm}
At the midpoint the two-point factors at times $j$ and $12-j$ cancel. To bound the remaining shift, assume a Hilbert-space expansion with compatible projections for one shell. Let $s_p,s_0$ be excited-to-ground ratios in the diagonal source two-point functions at separation $T_{\rm sep}=12a_{\rm lat}$, and $w_0$ the analogous diagonal wall ratio. The relative excited part $r$ of the rest source-wall correlator satisfies $|r|\le\sqrt{s_0w_0}$ by Cauchy--Schwarz. For real conventions with $1+r>0$, the factor multiplying the ground-normalized three-point numerator at the midpoint is
\begin{equation}
 \kappa_i=\frac{1}{1+r}\sqrt{\frac{1+s_0}{1+s_p}} .
\end{equation}
The source and sink excited vectors after propagation by $T_{\rm sep}/2$ have norms $\sqrt{s_p},\sqrt{w_0}$. Write $A,B,C'$ for the operator norms of the ground-excited, excited-ground and excited-excited blocks of the projected current with the ground kinematic factor included. For an effective value $R_6$, expanding the matrix element gives
\begin{align}
 |f_i-R_6|\le{}&|\kappa_i^{-1}-1|\,|R_6|+A\sqrt{s_p}\nonumber\\
 &+B\sqrt{w_0}+C'\sqrt{s_pw_0}.
 \label{eq:midnorm}
\end{align}
The norm bound uses a positive inner product in the projected sectors. Improved gauge actions can give negative spectral weights at short times~\cite{Necco04}, and a partially quenched representation of the connected current can have a non-Hermitian transfer matrix~\cite{Bernard13}. An application must justify positivity for the chosen projections and time range. In particular, a small source-wall cross term does not control the diagonal wall norm.

Including normalization and projection uncertainties in the bounds $b_i$ on $|f_i-R_6|$, the condition $4b_2+b_8<\cutCl$ suffices on Clover. For the Tsukuba cross-check use $\cutTs$. For equal bounds, sufficient limits are $.01875$ or $.00852$, respectively. Measuring more propagation times on both sides of the insertion~\cite{Hackett25} would help separate the two transition terms that enter together along $t_{\rm in}+t_{\rm out}=12a_{\rm lat}$.

A variational basis gives access to overlaps and projected current blocks~\cite{Bulava12}, but its largest singular value bounds the full norm only from below. An upper bound requires control of the omitted subspace. Appendix~\ref{app:basis} gives a version using time shifts, residual strengths with two currents and a single ceiling on the remaining block. A joint fit at three separations has recently been used for singly charmed baryon form factors~\cite{Lan26}.

\subsection{Restrictions on the shape of the correction}
Consider a correction $\Delta(t)$ to the plateau, with $q=t_8/t_2\simeq3.93$. A pure slope $a_1t$ would require $a_1\le-3.26$ or $-1.94\ {\rm GeV}^{-2}$ for reversal, driving $f_8$ below $-3.81$ or $-1.98$. Nonnegative unit flavor laws give $f_8\ge-.872$ since $J_0\ge-.404$. For a twice differentiable correction with $\Delta(0)=0$, interpolation at $0,t_2,t_8$ gives some $\xi\in(0,t_8)$ such that
\begin{align}
 \tfrac12t_8(t_8-t_2)\Delta''(\xi)
 &=\Delta_8-q\Delta_2\nonumber\\
 &\ge \frac q4 H_{\rm pl}-\left(1-\frac q4\right)(.872+y_8+u_8).
 \label{eq:curvature}
\end{align}
Thus positive curvature of at least $.0724$ or $.0273\ {\rm GeV}^{-4}$ is necessary somewhere. Charge conservation fixes the normalization but does not bound this curvature from above.

For a test anywhere on the plane we can cancel even a quadratic. For shells $1,5,8$ choose coefficients of signs $-,+,-$ with $\sum|q_i|=1$ and $\sum q_i t_i=\sum q_i t_i^2=0$. The weight $\sum q_i(J_i-1)$ lies in $[0,1]$ on both grids (Appendix~\ref{app:smooth}). Any bias $a_1t+a_2t^2$, however large, cancels. The projected upper bound stays negative at every insertion at one bar. For a nonnegative ground measure the minimum further tolerance per plateau sample is $.002615$ or $.001692$. Without extra tolerance a nonnegative measure requires any smooth correction vanishing at zero to satisfy $\Delta'''(t)\le-.1949$ or $-.1212\ {\rm GeV}^{-6}$ somewhere. Both thresholds are sharp for the seven projected intervals. A cubic can meet the latter threshold. A four-shell version works in the periodic box. Both tests concern the existence of negative charge and leave $D_0$ and the location undetermined.

A common nonnegative factor multiplying every magnetic value and its bar also cannot remove the negative projected signal at the plateau or at $3\le j\le9$. Substitution in Eq.~\eqref{eq:projection} makes the upper end affine in this factor with negative intercept and slope for both actions. The Tsukuba plateau gives $-.00510-.00148Z$. Flavor-dependent matching requires a separate treatment.

Spectral gaps become useful once the signs of the transition coefficients are specified. Consider the projected diagnostic
\begin{align}
 Y_j=-D_j^{\rm eff}&=-D_0+\int x^j\dd\alpha(x)
                 +\int y^{12-j}\dd\beta(y)\nonumber\\
 &\hspace{4mm}+\int x^jy^{12-j}\dd\gamma(x,y).
 \label{eq:projected}
\end{align}
Here $0\le x,y\le z_*=e^{-\delta}$. We vary the gap floor $\delta$ in lattice units. Single integrals represent excitations on one leg and the double integral excitations on both. This projected model omits the two-point factors of the measured ratio.

First assume $\alpha,\beta\ge0$ and $\gamma=0$. With all transitions of the same adverse sign, set $L_j=-D_j-u_{D,j}$, $U_j=-D_j+u_{D,j}$. For $l<j<r$ define
\begin{equation}
 A_j=\frac{\sinh[(r-j)\delta]}{\sinh[(r-l)\delta]},\qquad
 B_j=\frac{\sinh[(j-l)\delta]}{\sinh[(r-l)\delta]} .
 \label{eq:bridge}
\end{equation}
Then $D_0\ge0$ implies
\begin{equation}
 L_j+(1-A_j-B_j)D_0\le A_j U_l+B_j U_r .
 \label{eq:sinh}
\end{equation}
Indeed each one-leg term $v_i$ obeys $v_{i-1}+v_{i+1}\ge2\cosh(\delta)v_i$. Subtract the solution of the equality with the same boundary values. A positive interior maximum is impossible for $\delta>0$. Applying this to $Y_i+D_0$ gives Eq.~\eqref{eq:sinh}, with linear interpolation at zero gap.

For $l=1,r=11$, equality at $j=5$ limits $\delta$ to $.20111$ on Clover and $.28281$ on Tsukuba. At each limiting gap, the positive combination $a z_*^i+b z_*^{12-i}$ through $U_l,U_r$ meets all intervening intervals, proving sharpness. The coefficients are $(.01503,.02512)$ and $(.01514,.01697)$, respectively. Restricting the test to $3\le j\le9$ raises the limits to $.38340$ and $.55421$. The full exclusion relies on data near the endpoints.

A mixed term with $x=y=z_*$ is constant in $j$ and can generate the intersection in Eq.~\eqref{eq:intersection}. Its minimum absolute coefficient if acting alone is $(-\sup I)e^{12\delta}$, since $x^jy^{12-j}\le z_*^{12}$. This is $.0657$ and $.0398$ at $\delta=.14324$, or $.512$ and $.310$ at $.3143$.

\begin{table}[!tbp]
\caption{Minimum $\mathcal N$ for a free or nonnegative $D_0$. All eleven insertions and the reconstructed plateau constraints are used. The last column gives the minimum for nonnegative $D_0$ using only $3\le j\le9$ without the averages. Each value is the optimum of a separate fit.}
\label{tab:jointtime}
\begin{ruledtabular}
\begin{tabular}{lrrrr}
Action&$\delta$&Free&$D_0\ge0$&Central\\\hline
Clover&0&.04391&.05144&.03771\\
Clover&.14324&.04391&.05332&.03787\\
Clover&.2500&.04400&.08245&.05451\\
Clover&.3143&.04685&.13759&.07738\\
Tsukuba&0&.05680&.06033&.04792\\
Tsukuba&.14324&.05680&.06037&.04792\\
Tsukuba&.2500&.05682&.06497&.05027\\
Tsukuba&.3143&.05963&.08126&.05620
\end{tabular}
\end{ruledtabular}
\end{table}
\subsection{The cost in the separate ratios}
Apply the three exponential terms in Eq.~\eqref{eq:projected} separately to each ratio $R_{rj}$ with constant $G_r$ and real signed measures. Define the total absolute amplitude before propagation by
\begin{align}
 \mathcal N&=\sum_r |c_r|\left(\|\alpha_r\|+\|\beta_r\|+
                 \|\gamma_r\|\right),\nonumber\\
 D_0&=3/8+\sum_r c_rG_r .
 \label{eq:norm}
\end{align}
We minimize the sum of total variations with the weights $|c_r|$ of the charge projection, allowing the transition amplitudes to vary independently across shells.

At $\delta=.14324$ reversal raises the minimum by $21.4\%$ for Clover and $6.3\%$ for Tsukuba. At $.3143$ the ratios of minima are $2.94$ and $1.36$ (Table~\ref{tab:jointtime}). Omitting the four weighted means leaves the tabulated optima unchanged, and allowing mixed terms changes the minima by less than $2\times10^{-6}$ at the tested gaps (Appendix~\ref{app:timebound}). Because oppositely signed amplitudes at nearby energies can nearly cancel throughout the window, the time dependence alone gives no upper limit on $\mathcal N$.

One can also allow a different sign for each leg in each Sachs ratio while holding it fixed over the spectrum of that leg. With no mixed terms, reversal requires $\delta\le.22920$ or $.29595$, respectively. At $.3143$ a signed mixed amplitude of at least $.34057$ or $.05137$ is then required in the normalization of Eq.~\eqref{eq:norm}. These sharp constraints use the four separate time series (Appendix~\ref{app:timebound}).
\subsection{Spectral gaps and heavy-baryon comparisons}
Ground-state fits alone can misestimate excitation gaps. In Fig.~2 of Ref.~\cite{BaekIso}, three fits that preserve the meson spectrum underestimate the first $\xiq$ gap of the reference Hamiltonian by $33$--$39$ MeV. For $\om$ we use the positive-parity rest energies $3.733(13)$ and $4.417(32)$ GeV from lattice spectroscopy~\cite{audSpectrum}. The central difference gives $\delta=.3143$ at $a_{\rm lat}^{-1}=2.176$ GeV. With continuum dispersion and momenta $2\pi\sqrt i/(32a_{\rm lat})$, the same levels give moving gaps $.3109$ and $.3013$ on shells 2 and 8. The mixed contribution from these levels changes from its midpoint by at most $1.73\%$ or $6.75\%$ on the eleven times. Indeed the relative factor is $\exp[(j-6)(\delta_f-\delta_i)]$. A sizeable shift could therefore show little time dependence even without equal gaps.

In the isospin limit $\om\pi$ has the wrong isospin, but an isoscalar two-pion pair in an $S$ wave is allowed. The noninteracting energy increment with both pions at rest is $2a_{\rm lat}m_\pi=.14324$ using Ref.~\cite{uspinPACS}, Table III. Interactions, momentum sharing and the operator overlaps matter. In particular, a factorized spectator contribution can cancel in the ratio. A moving-frame projector can also admit opposite-parity states~\cite{GockelerMoving,StokesParity}. The two reference gaps thus illustrate possible scales without setting a lower bound.

Table~I of Ref.~\cite{uspinB} gives $\Xi_{cc}^{++}$ electric plateaus $1.580(29),1.068(35)$ and two-state estimates $1.589(57),1.121(185)$ on shells 2 and 8. The tabulated fit in their Eq.~(20) reproduces the Tsukuba data at all eleven times within $.265$ and $.581$ bars, respectively. The central changes are $+.57\%$ and $+4.96\%$. After division by charge two, the electric part of the change in $8D$ is only $+.0079$. Taking the plotted midpoints as reference instead gives $+2.85\%$ and $+13.09\%$, yet the combination changes by $-.0244$. The fitted electric contribution to $\mathcal N$ is $.115$, using $|b_1|+|b_2|$ from that table with weights $4/[16(1+\tau_2)]$ and $1/[16(1+\tau_8)]$. The two shells largely cancel in $8D$.

On a heavier ensemble ($m_\pi\simeq700$ MeV), the $\Xi_{cc}$ summation estimate at $10,12,14a$ minus the $12a$ plateau gives $-4.4\%,-21.3\%$ on those shells and $+.031$ in the electric part of $8D$~\cite{Can14}. Figure~3 of that work gives charge-normalized plateau values $.810(17),.529(29)$ and summation estimates $.775(148),.416(269)$. The summation errors exceed the observed shifts.

For the same near-physical ensemble, the rest $\Omega_{cc}^+$ effective mass in Fig.~3 of Ref.~\cite{Bahtiyar18} falls from $3.836(7)$ at $6.5a$ to $3.739(7)$ at $12.5a$ and $3.724(9)$ GeV at $18.5a$, compared with $3.719(10)$ GeV fitted over $14$--$30a$. The longer separations in Fig.~7 probe a spin-changing transition, while the summation test in Table~XII of Ref.~\cite{Can15} uses the $\Omega_{cc}^*$.
Heavy-quark symmetry relates radiative amplitudes~\cite{PPKorner94}, but these spin-changing form factors~\cite{Ramalho} leave the transition strengths in the elastic $\om$ ratios undetermined.
\subsection{Comparison with nucleon plateaus}
\label{sec:nucleon_time}
\begin{table}[!tbp]
\caption{Changes from the nucleon plateau for summation (S), two-state fits (T) and a longer plateau (P). The two percentages refer to the respective electric plateaus. The last column includes magnetic changes. The $\Omega_{cc}^+$ rows give the minimum change in one electric plateau, holding all other samples at the edge most favorable to reversal.}
\label{tab:nucleon_time}
\begin{ruledtabular}
\small
\setlength{\tabcolsep}{3pt}
\begin{tabular}{llrrr}
Sample & Test & Lo (\%) & Hi (\%) & $\delta(8D)$\\\hline
E5~\cite{Capitani15N} & S & $-4.2$ & $-5.7$ & $+0.063$\\
E5 & T & $-9.4$ & $-2.4$ & $+0.200$\\
$N_f=2$~\cite{Alexandrou17N} & S & $-6.9$ & $-25.5$ & $+0.085$\\
$N_f=2$ & T & $+0.6$ & $-12.1$ & $-0.064$\\
$N_f=2+1+1$~\cite{Alexandrou19N} & S & $-4.7$ & $-18.7$ & $+0.053$\\
$N_f=2+1+1$ & T & $-4.8$ & $-16.5$ & $+0.066$\\
$N_f=2+1+1$ & P & $-4.0$ & $-14.2$ & $+0.062$\\
PACS~\cite{Tsuji24N} & P & $-1.1$ & $-1.4$ & $+0.029$\\\hline
$\Omega_{cc}^+$ Clover & Lo & $-2.27$ & $0$ & $+0.088$\\
$\Omega_{cc}^+$ Clover & Hi & $0$ & $+10.86$ & $+0.088$\\
$\Omega_{cc}^+$ Tsukuba & Lo & $-1.38$ & $0$ & $+0.053$\\
$\Omega_{cc}^+$ Tsukuba & Hi & $0$ & $+6.90$ & $+0.053$
\end{tabular}
\end{ruledtabular}
\end{table}
Table~\ref{tab:nucleon_time} compares each alternative isovector nucleon estimate to a reference plateau at fixed unit charge. With $\tau=Q^2/(4m_N^2)$, the change $\delta f=(\delta G_E+\tau\delta G_M)/(1+\tau)$ enters through $\delta(8D)=\delta f_{\rm hi}-4\delta f_{\rm lo}$. We pair $\bm p$ and $2\bm p$, using the actual transfer at each momentum.

Among eleven two-flavor ensembles~\cite{Capitani15N}, E5 has transfers close to ours, $(0.356,1.233)\gev$, but a heavy pion of $457$ MeV. Using shells 1 and 4 in Tables I and VI--XVI, we find median absolute changes in $8D$ from the $1.1\fm$ plateau of $0.039$ for summation and $0.094$ for two-state fits with gaps fixed at $m_\pi$ and $2m_\pi$. 

For three near-physical ensembles we use shells 2 and 8. At $1.13\fm$ the two methods give opposite signs for the shift at $(0.145,0.527)\gev$ (Tables VIII and IX of Ref.~\cite{Alexandrou17N}, using the electric transfers). We read both channels from Fig.~7 of Ref.~\cite{Alexandrou19N} at $(0.113,0.417)\gev$ and Figs.~7 and 18 of Ref.~\cite{Tsuji24N} at $(0.030,0.116)\gev$, applying $Z_V=0.96677$ to the latter. The plateau comparisons use $14a$ to $20a$ ($1.12$ to $1.60\fm$) and $16a$ to $19a$ ($1.01$ to $1.21\fm$), respectively.

The central shifts span the reversal thresholds, although varying each Sachs input within its quoted error admits zero change in every comparison. We use the spread to gauge the size of extraction effects without transferring a bound from nucleons to the $\om$.
\section{Radial resolution with two or three momenta}
\label{sec:window}
To compare resolutions around $1\fm$ take
\begin{equation}
 |f_i-y_i|\le u_i+\varepsilon,\qquad i\in{\cal S},
 \label{eq:box}
\end{equation}
as a benchmark for isolated ground samples, varying errors independently about plateau centers.

\subsection{A two-momentum measurement}
Assume in this section that $\mu_S,\mu_C$ are nonnegative unit measures and $B_S\le B$. The motivation is the diagonal overlap of the good current at $q^+=0$ in a valence light-front description~\cite{tpBurkardt,LFMiller}. In the full distribution antiquarks enter with opposite sign. Connected contractions isolated by a valence replica~\cite{Della} carry no general positivity guarantee either. The valence strange quark here also distinguishes this problem from a strange-current measurement on a nucleon~\cite{PPMaas17}.

A moment limits how far negative mass can be moved. Without such control, convolution of rings at the first zeros of the $J_i$ produces a positive unit law invisible at all seven nonzero transfers. Convolving once more with a ring of arbitrarily large radius moves its support out of any fixed disk. Appendix~\ref{app:rings} completes the normalized example.

\begin{figure*}[!tbp]
\centering\includegraphics[width=.98\textwidth]{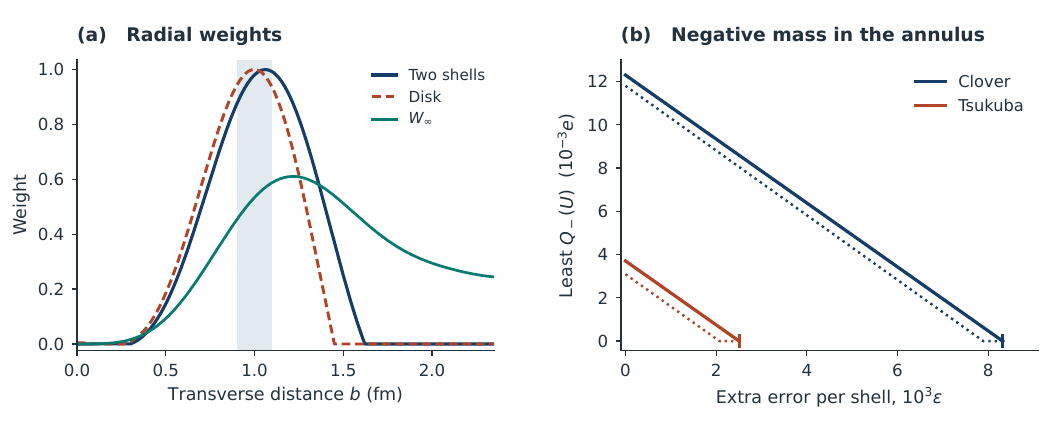}
\caption{Resolving a signed charge. (a) Clover weights for the broad test, the two-shell localized charge and the disk. The shaded strip marks $0.9$--$1.1\fm$. (b) Minimum negative mass in $U=(.30,1.65)\fm$ as the seven plateau boxes are widened at the reference strange moment caps. The solid lines enclose the optima to plotting precision. Dotted lines show the simpler lower bound from $\mathcal X$. Vertical ticks mark the loss of the optimized guarantee.}
\label{fig:window}
\end{figure*}
Consider only shells 3 and 8. With $b$ numerical in fm and $J_i=J_0(k_i b)$ put
\begin{align}
 p(b)&=.6203-1.0549 J_3+.4400 J_8,\nonumber\\
 \eta(b)&=.0055+.129 b^2,\qquad w(b)=[p(b)-\eta(b)]_+ .
 \label{eq:p}
\end{align}
We obtained $p$ by optimizing a two-shell linear combination on a grid and checked the rounded coefficients on the whole half-line. On both transfer lists,
\begin{equation}
 p\ge0,\qquad 0\le w\le{\bf1}_U,\qquad U=(.30,1.65)\fm .
 \label{eq:window}
\end{equation}
The peak of $w$ is close to unity at $1.06\fm$ (Fig.~\ref{fig:window}). Since $0\le p-w\le\eta$, its integral against the charm law can be dropped with the favorable sign, while the strange contribution is bounded by its second moment. Hence
\begin{align}
 \qm(U)\ \ge -Q_w\ \ge {}&
 1.0549 f(t_3)-.4400 f(t_8)-.6203 \nonumber\\
 &-\frac{.0055+.129 B_S/\mathrm{fm}^2}{3}.
 \label{eq:resolved}
\end{align}
If a flavor law is signed, one can instead subtract the additional error $\int\eta\,(4\dd\mu_C^-+\dd\mu_S^-)/3$ on the right, assuming finite absolute moments. Here $\mu_A^-$ denotes the negative part of the flavor measure.

For each action use the projection in Eq.~\eqref{eq:projection}. Suppose the ground samples obey $|f(t_i)-y_i|\le u_i+\epsilon_i$. Only a downward error on shell 3 and an upward error on shell 8 are adverse. Equation~\eqref{eq:resolved} guarantees $Q_w<0$ provided
\begin{align}
 1.0549\epsilon_3+.4400\epsilon_8
 &<.043(B_*-B_S)/\mathrm{fm}^2 ,\nonumber\\
 B_*/\mathrm{fm}^2
 &=\begin{cases}.46912&\text{Clover},\\ .27673&\text{Tsukuba},\end{cases}
 \label{eq:budget}
\end{align}
with both limits rounded down. For example, at $B_S\le .25\fm^2$ and zero extra errors the two lower bounds on $-Q_w$ exceed $.00942$ and $.00114$, respectively. At the reference moments the corresponding bounds exceed $.01179$ and $.00309$, allowing equal extra errors of $.00789$ and $.00206$ per shell.

For a correlated analysis we propose evaluating on every matched jackknife sample
\begin{equation}
 \mathcal X=1.0549 f(t_3)-.4400 f(t_8)-.043 B_S/\mathrm{fm}^2 .
 \label{eq:jack}
\end{equation}
A one-sided lower limit above $\Xcrit$ suffices for $Q_w<0$. Combining the inputs on each resample retains correlations with the low-$t$ strange slope fit, whose extrapolation error must also be included.

We evaluate the plateau estimate $\mathcal X_{\rm pl}$ using $y_3,y_8$ and $B_S^{\rm ref}$. The original analysis~\cite{uspinB} reports single-elimination jackknife errors, but the joint samples are unavailable to us. If the six marginal errors refer to common deletions at fixed $M,t_i$, the triangle inequality for centered jackknife vectors gives, in fm units,
\begin{align*}
 \operatorname{SE}_{\rm JK}(\mathcal X_{\rm pl})\le s_{\max}
 &=1.0549u_3+.4400u_8\\
 &\quad+.043\left(\tfrac23 s_R+\tfrac{h^2}{M^2}s_g\right),
\end{align*}
where $s_R,s_g$ refer to $R_E^S,g_S$. We obtain $\mathcal X_{\rm pl}=.64480,.63563$ and $s_{\max}<.01111,.01068$ for Clover and Tsukuba, respectively. These widths assign no confidence level.

For Clover, allowing $\beta=0,1,2$ times all six half-widths leaves respective margins $\mathcal X_{\rm pl}-\beta s_{\max}-\Xcrit$ of $.02267,.01156,.00045$. At the adverse corner for $\beta=2$, a further decrease of $.00043$ in $f_3$ alone removes the guarantee. Starting at the centers would require a decrease of about $.0215$. The two-width margin on Tsukuba is $-.00785$.

Repeating the calculation at each insertion with the same moment allowance, the largest Clover margin is $.01277$ at $j=6$ for $\beta=1$ and $.00243$ at $j=2$ for $\beta=2$. The latter falls to $.00022$ on restricting to $3\le j\le9$. The strongest two-width constraint thus comes from near the source, where excited states have had little time to decay.

An earlier calculation at the same separation with a different valence strange mass gave $R_E^S=.313(16)\fm^2$~\cite{Can15}. Replacing only the radius, holding $g_S$ fixed and allowing two widths on the four Sachs inputs puts the crossing at $.31329\fm^2$. The earlier radius illustrates this sensitivity without providing a ground-state bound.

The direction of systematic shifts matters as well. Varying each shell independently by half the action spread reduces the margin by $.02520$ and erases both guarantees at the reference moments. With one common multiplier in $[-1,1]$ for the half-difference vector the loss is only $.00437$, so Clover retains its sign. Both comparisons are insensitive to a shared bias.

At the midpoint the margin on Clover exceeds $.01300$ at the reference moment and one bar. Using the corrections of Eq.~\eqref{eq:H}, a sufficient condition for $Q_w<0$ is
\begin{equation*}
 .4400\Delta_8-1.0549\Delta_3+
 .043(B_S-B_S^{\rm ref})/\mathrm{fm}^2<.01300 .
\end{equation*}
The Tsukuba margin changes sign between $j=5$ and 6, reaching $-.00088$ at the midpoint despite all eleven negative $D_j$.

\begin{table}[!tbp]
\caption{Optimal tolerance for the open annulus at $B=B_S^{\rm ref}$. The mass row uses all seven intervals at $\varepsilon=0$. The last row gives the critical half-width of an open band centered at $1\fm$.}
\label{tab:best}
\begin{ruledtabular}
\small
\begin{tabular}{lrr}
Quantity&Clover&Tsukuba\\\hline
Best pair $(3,8)$&.00802628&.00220835\\
Best triple $(2,3,8)$&.0083210&.0025077\\
All seven&.0083210&.0025077\\
Infimum of $\qm(U)$&.012294&.003705\\
Half-width (fm)&.5941--.5942&.6536--.6537
\end{tabular}
\end{ruledtabular}
\end{table}
\subsection{An optimal selection of shells}
Let $\varepsilon_{\rm ann}$ be the infimum of the additional tolerance in Eq.~\eqref{eq:box} for which $\qm(U)=0$ becomes possible. Only the negative part inside the open annulus counts. Endpoint atoms are outside. To find a lower bound, generalize Eq.~\eqref{eq:p} to
\begin{align}
 p&=c+\sum_{i\in\mathcal S}q_i J_i,\quad\sum_i|q_i|=1,\nonumber\\
 \eta&=\eta_0+\eta_2 b^2,\quad w=[p-\eta]_+ ,
 \label{eq:general}
\end{align}
using $b$ in fm and $B$ in $\mathrm{fm}^2$ in numerical expressions. Take $\eta_0,\eta_2\ge0$ and require $p\ge0$, $w\le M_w{\bf1}_U$. The proof of Eq.~\eqref{eq:resolved} gives
\begin{align}
 M_w\qm(U)&\ge -Q_w\ge L_{\cal S}(B)-\varepsilon,\nonumber\\
 L_{\cal S}(B)&=-c-\sum_i(q_i y_i+|q_i|u_i)
                 -(\eta_0+\eta_2 B)/3 .
 \label{eq:margin}
\end{align}
Thus $L_{\cal S}$ is a lower bound on $\varepsilon_{\rm ann}$. A matching upper bound requires a distribution that removes all negative mass from $U$. We construct such distributions using one charm ring and three or four strange rings (Appendix~\ref{app:rings}).

Shells 2 and 8 measure $D_0$. Adding shell 3 gives the optimal triple in Table~\ref{tab:best}. The maximum possible gain from the other four is below $5\times10^{-9}$ in extra tolerance. This comparison holds throughout $.15\le B\le .34$ on Clover and $.15\le B\le .24$ on Tsukuba. At the reference moments any other pair or triple has a strictly smaller tolerance. The ranking applies to this annulus with independent rectangular tolerances.

Figure~\ref{fig:window}(b) shows the full minimum-charge curve. Its upper and lower bounds differ by less than $6.5\times10^{-9}$ in charge units. For a symmetric open band $(1-d,1+d)\fm$ we also determined the infimum of $d$ for which its negative mass must be positive at $\varepsilon=0$. The smaller critical half-width, about $.59\fm$, is nearly six times the half-width of $[.90,1.10]\fm$.

\subsection{Localization with unknown slope}\label{sec:slope}
On Clover let $f_i=y_i+\xi_i+\Delta(t_i)$ with $|\xi_i|\le u_i+\varepsilon$, $\Delta(0)=0$ and $\Delta''\le K$ on $[0,t_8]$, $K\ge0$. The unrestricted slope is in the Dirac projection versus $Q^2$. At the reference strange cap the following suffices for $\qm(U)>0$.
\begin{equation}
 \varepsilon+.172407\,\mathrm{GeV}^4 K<.00304970 .
 \label{eq:curve}
\end{equation}
Indeed, choose the triple in Eq.~\eqref{eq:general} to have $\sum q_it_i=0$, $q_2,q_3<0<q_8$. Concavity of $\Delta-Kt^2/2$ bounds $\sum q_i\Delta_i$ above by $K\sum q_i t_i^2/2$. Appendix~\ref{app:rings} brackets both intercepts. With the unrounded coefficients, eliminating negative mass in $U$ at $\varepsilon=0$ requires curvature at least $.017689\ {\rm GeV}^{-4}$ somewhere. At $K=0$ the sign also survives each insertion separately for $1\le j\le9$ with $\varepsilon=.00152$. On Tsukuba a slope alone suffices to empty the annulus of negative charge.

\subsection{A disk inside the nominal half-box radius}
\label{sec:disk}

To avoid assigning weight beyond half the nominal box length, $16h/(2.176\,{\rm GeV})=1.45093\fm$, we restrict the continuum kernel to $b<1.45\fm$. This restriction does not remove finite-volume effects from the input form factors. With $b$ in fm, take
\begin{align}
 p_{\rm disk}={}&.55393+.12711J_1-.45868J_3\nonumber\\
       &-.84149J_4+.62385J_8,\nonumber\\
 w_{\rm disk}={}&[p_{\rm disk}-.15994b^2]_+ .
 \label{eq:disk}
\end{align}
Here $w_{\rm disk}(0)=.00472$ and $w_{\rm disk}(.9982)>.9998$. For both actions $p_{\rm disk}\ge0$ and $w_{\rm disk}\le{\bf1}_{b<1.45}$. To verify this, linearly interpolate $p_{\rm disk}$ and $p_{\rm disk}-.15994 b^2$ on cells of width $\ell$ split at 1.45. The error is at most $23.01\ell^2/8$ by $|J_0''|\le1/2$. Subdivision until the endpoint margins exceed this error covers $[0,5]$ in 96 and 97 cells, respectively. Beyond 5 the four oscillatory terms sum to less than .351 in absolute value using the decreasing envelope $(J_0^2+J_1^2)^{1/2}$.

Replacing $J_i$ by $f(t_i)$ in $p_{\rm disk}$ gives $\langle p_{\rm disk}\rangle$. The argument of Eq.~\eqref{eq:resolved} yields
\begin{equation}
 Q_{w_{\rm disk}}\le \langle p_{\rm disk}\rangle+.15994 B_S/(3\,{\rm fm}^2).
\end{equation}
At one bar and the reference moments, $Q_{w_{\rm disk}}<-.01033$ for Clover and $<-.000370$ for Tsukuba. The corresponding sufficient ceilings on $B_S$ are $.38870$ and $.21176\,{\rm fm}^2$. Equal extra errors per shell of .00504 and .00018, respectively, still preserve the sign at the reference moments.
\section{A test with one charm measurement}
\label{sec:flavor}
Put $D_A=(3-4A_2+A_8)/8$, so $3D_0=4D_C-D_S$. Suppose
\begin{equation}
 \mu_C\ge0,\quad B_C\le B_c,\quad D_S\ge d_s>0 .
 \label{eq:hyp}
\end{equation}
Unless indicated otherwise, take $B_c=B_C^{\rm ref}$. For example, $|S_i-S_i^{\rm ref}|\le.010$ on $i=2,8$ gives $d_s=D_S^{\rm ref}-.050/8$. Measuring $D_S$ on matched samples retains the correlation between the two shells.

\begin{table}[!tbp]
\caption{Minimum charm sample for $D_0\ge0$ under Eq.~\eqref{eq:hyp} at the reference caps and specified strange floor. Differences are relative to Eq.~\eqref{eq:dip}.}
\label{tab:charm}
\begin{ruledtabular}
\small
\setlength{\tabcolsep}{2pt}
\begin{tabular}{crrrr}
Shell&\multicolumn{2}{c}{Clover}&\multicolumn{2}{c}{Tsukuba}\\
$i$&Minimum&Difference&Minimum&Difference\\\hline
1&.93543&.00030&.93274&.00029\\
2&.87815&.00139&.87328&.00139\\
3&.82751&.00351&.82092&.00356\\
4&.78295&.00679&.77504&.00696\\
5&.74394&.01130&.73505&.01166\\
6&.70998&.01706&.70041&.01770\\
8&.65545&.03227&.64528&.03369
\end{tabular}
\end{ruledtabular}
\end{table}
\subsection{An attainable threshold for each shell}
The charm laws that could remove the negative sign obey $D_C\ge d_s/4$. To minimize $C_i$ over these laws find $\alpha_i,\lambda_i>0$ such that, in fm units,
\begin{align}
 J_i(b)&\ge 1-\alpha_i b^2+\lambda_i W_\infty(b),\nonumber\\
 C_i&\ge 1-\alpha_i B_c+\lambda_i d_s/4 .
 \label{eq:tangent}
\end{align}
The second line follows by integration. For the indicated inputs a single two-ring law attains \emph{all seven} bounds simultaneously. Choose $r$ from
\begin{equation}
 \frac{W_\infty(r)}{r^2}=\frac{d_s}{4 B_c},\qquad
 \mu_C=(1-u)\delta_0+u\delta_r,\quad u=B_c/r^2 .
 \label{eq:two}
\end{equation}
The solution near $.43\fm$ gives $(r,u)=(.432556,.312033)$ and $(.438927,.316180)$, respectively. Impose equality and tangency at $r$ in the first line of Eq.~\eqref{eq:tangent}. The functions also agree at zero. Appendix~\ref{app:charm} checks the global inequality and constructs admissible strange laws at the chosen floor.

Since Eq.~\eqref{eq:two} attains all seven minima together, the last row alone fixes the threshold for equal absolute errors about the reference curve. With the reference cap and the two strange tolerances above, $C_8<.65545$ suffices on Clover. More generally, insert the actual moments and strange combination in the single variable
\begin{equation}
 {\cal Y}=1-C_8-\alpha_8 B_C+\lambda_8D_S/4 .
 \label{eq:charmtest}
\end{equation}
In fact $-D_0\ge4{\cal Y}/(3\lambda_8)$ by the first line of Eq.~\eqref{eq:tangent}. For a conservative rounded test take $(\alpha_8,\lambda_8)=(9.65756079,12.27906066)$ or $(9.67633569,12.34024056)$. Increasing $\alpha_8$ and decreasing $\lambda_8$ preserves the first inequality in Eq.~\eqref{eq:tangent}. With these coefficients the test remains sufficient even when the true moments differ from their references.

Table~\ref{tab:charm} uses flavor constraints alone. If we added the one-bar Clover total at shell 8, the same strange interval would already force $C_8=(3f_8+S_8)/4>.67473$. The charm test addresses independent information about the ground form factors.

The margin is sensitive to the charm moment cap. Reoptimizing at $B_c=B_C^{\rm ref}+.003\fm^2$ reduces the last-row differences to $.00336$ and $.00472$. At an increase of $.004\fm^2$ the shell-8 margins are negative. A measurement should keep the correlation between the radius and the high-momentum value.

\subsection{A check using the published fit errors}
To test the dependence on the dipole form, we vary all six parameters in Table~\ref{tab:inputs} independently within their printed errors multiplied by $\beta$, keeping a common parameter set across momenta. We evaluate $D_0$, $\mathcal X$ and $\mathcal Y$ without assuming spatial positivity. At $\beta=1$ the maximum $D_0$ is $-.00489$ or $-.00501$. The minimum excess of $\mathcal X$ above its threshold is $.00472$ or $.00467$, and the minimum $\mathcal Y$ is $.03588$ or $.03613$. Even at $\beta=2$ the excess in $\mathcal X$ exceeds $.00164$ or $.00136$, respectively. These extrema follow by testing the 64 corners. Each first derivative has constant sign on its parameter box, checked by interval evaluation after factoring $g_A$ from the derivative in $R_M^A$.

The fitted shapes disagree with the published totals. The least $\beta$ for which the predicted electric totals enter all seven one-bar intervals is between $7.0194$ and $7.0195$ on Clover and between $3.7278$ and $3.7279$ on Tsukuba. Each electric prediction increases with $R_E^S$ and decreases with $R_E^C$. At the maximizing corner shell 8 still fails at each lower endpoint, while all seven pass at the upper endpoint. The central magnetic predictions already pass. Section~\ref{sec:examples} shows how the sign can reverse at the same central radii once we relax the dipole form.
\section{Spectral constraints on the density at one radius}
\label{sec:price}

\begin{table}[!tbp]
\caption{Minimum spectral variation required by $\rho(1\fm)\ge0$ for the seven total plateau intervals. Entries are rounded infima at $\beta=1$, $\varepsilon=0$. Each lower bound uses only shells 1, 4 and 8. Feasible spectra satisfy \emph{all seven} intervals.}
\label{tab:total}
\begin{ruledtabular}
\begin{tabular}{lrr}
Criterion&Clover&Tsukuba\\\hline
$V_f$&22.56&16.89\\
$V_S+V_C$&43.42&29.29\\
$V_S+.2 V_C$&34.49&21.57
\end{tabular}
\end{ruledtabular}
\end{table}
\subsection{A dispersive class}
\label{sec:gap}
For the connected replica current we take as benchmark lower edges $s_C=J=(3.0969\,{\rm GeV})^2$ and $s_S=s_f=a$ in the timelike squared mass. In the strange channel the $\xiq\bar K$ fluctuation admits an anomalous triangle threshold~\cite{PPJPAC22,Periphery,LinSigma,Correia,Guo2020Triangle}. In terms of masses $M,m,\mu_K$ for $\om,\xiq,K$,
\begin{equation}
 \Delta_K=M^2-m^2-\mu_K^2,\qquad a=4\mu_K^2-\Delta_K^2/m^2 .
 \label{eq:gap}
\end{equation}
Here $\Delta_K>0$ and $M<m+\mu_K$. Completing the square in the denominator of the triangle gives a zero inside the Feynman parameter domain at $s=a$. For example, with $z$ the baryon parameter, the kaon parameters are equal at the zero and $z=1-m/\sqrt{M^2-a/4}$. Using $(3.7259,3.62155,.493677)$ GeV~\cite{LHCbomega,LHCbmass,KaonMass} gives $\sqrt a=.97674$ GeV. The scale $h/(2\mu_K-\sqrt a)=18.6\fm$ compares exponents only. The kaon vertex itself requires timelike input~\cite{Roberts2021Kaon,KaonLat,Stamen}.

At fixed $M$ and $\mu_K$, the $\xiq$ masses of Noh \emph{et al.}~\cite{Noh2025ThreeBody} without and with a three-quark force ($3.6063$ and $3.5868$ GeV) give $\sqrt a=.97162$ and $.96352$ GeV. Varying both baryon masses together gives $.97605$ and $.97569$ GeV for TH1 and TH2~\cite{Baek2027PPNP}. For the bounds we use the measured masses and assume no lower connected contributions. The full isoscalar electromagnetic current allows a three-pion cut~\cite{Kaiser}.

Following the signed-measure formulation of finite moment problems~\cite{Beurling}, for $F\in\{f,S,C\}$ take real signed spectra of finite total variation,
\begin{align}
 F(t)&=\int_{s_F}^\infty\frac{s}{s+t}\,\dd\sigma_F(s),
 &\int\dd\sigma_F&=1,\nonumber\\
 V_F&=\int|\dd\sigma_F|,
 &\rho_F(b)&=\int \Phi_b(s)\,\dd\sigma_F(s),\nonumber\\
 \Phi_b(s)&=\frac{s}{2\pi h^2}K_0(b\sqrt{s}/h).
 \label{eq:rep}
\end{align}
The density formula holds for $b>0$ by the two-dimensional Yukawa transform. For a cut, $\dd\sigma_F={\rm Im}\,F(-s-i0)\dd s/(\pi s)$, with separate atoms for poles. We assume finite variation in Eq.~\eqref{eq:rep} for the connected spectra. Normalization requires $V_F\ge1$. If $F=O(t^{-2})$ and the first absolute spectral moment is finite, $\int s\,\dd\sigma_F=0$, which requires cancellations. Finite variation excludes an exact dipole since Eq.~\eqref{eq:rep} permits at most $O(\epsilon^{-1})$ growth a distance $\epsilon$ from a finite point on the cut.

To state the pointwise test define
\begin{align}
 g_b(s)&=\Phi_b(s)/\Phi_b(a),\quad Z_t(s)=(a+t)/(s+t),\nonumber\\
 \mathcal U_b&=2(1+V_C)\Phi_b(J)/\Phi_b(a) .
 \label{eq:Z}
\end{align}
Since $\Phi_b(s)$ decreases for $b\sqrt{s}/h\ge4$, a nonnegative total density at $b=1\fm$ would require
\begin{equation}
 \int g_b\,\dd\sigma_S\le \mathcal U_b .
 \label{eq:necessary}
\end{equation}
Indeed the positive part of the charm spectrum has mass $(1+V_C)/2$.

\subsection{The price of a nonnegative density}
Under Eq.~\eqref{eq:box} and $\rho(1\fm)\ge0$, take separate infima of $V_f$ and $V_S+\kappa V_C$, allowing limiting masses and signed flavors. Write $l_i=\beta u_i+\varepsilon$, with $\beta=1$ by default.
To derive the first row of Table~\ref{tab:total} let $g=\Phi_{1\fm}(s)/\Phi_{1\fm}(a)$ and choose $q_i$ and $\lambda>0$ such that
\begin{align}
 \mathcal R(s)&=\sum_{i=1,4,8} q_i Z_{t_i}(s)-\lambda g(s),\nonumber\\
 |\mathcal R(s)+1|&\le r,\qquad s\ge a .
 \label{eq:3kern}
\end{align}
All sums in this subsection run over the indicated three shells. For $\rho(1\fm)\ge0$, integration of $-\mathcal R-1$ yields
\begin{align}
 V_f&\ge\frac{\mathcal L(q)-1}{r},\nonumber\\
 \mathcal L(q)&=\sum_i\frac{a+t_i}{t_i}
 \left[q_i(y_i-1)-|q_i|l_i\right].
 \label{eq:direct}
\end{align}

To obtain the other rows, use different coefficients satisfying $|\mathcal R-c_S|\le r$ on $[a,\infty)$ and $|\mathcal R-c_C|\le\kappa r/4$ on $[J,\infty)$, with $c_S=1-\kappa/2$, $c_C=-\kappa/4$. Integrating $\mathcal R$ against $\dd\sigma_S-4\dd\sigma_C$ gives
\begin{equation}
 V_S+\kappa V_C\ge [3\mathcal L(q)-c_S+4c_C]/r .
 \label{eq:fltrade}
\end{equation}
Appendix~\ref{app:front} gives explicit coefficients and matching spectra. The upper and lower bounds differ by less than $2\times10^{-6}$ over the triangle with vertices $(\beta,\varepsilon)=(1,0),(1.1,0),(1,.00045)$. Outside this triangle Eqs.~\eqref{eq:direct} and \eqref{eq:fltrade} still hold. Other coefficients may give stronger inequalities there.

\begin{figure*}[!tbp]
\centering\includegraphics[width=.98\textwidth]{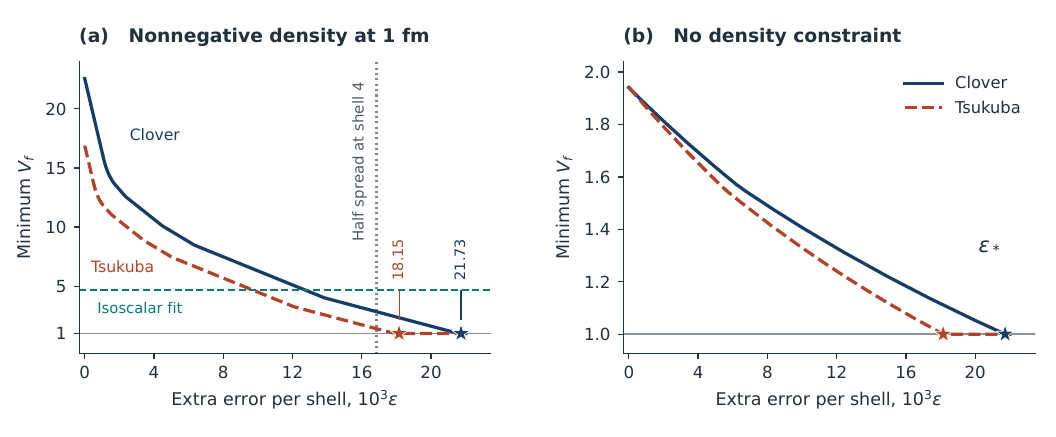}
\caption{Minimum variation of a signed total spectrum fitting all seven shells. (a) Nonnegative density at $1\fm$. The vertical line indicates half the inter-action spread at shell 4. The horizontal reference is the nucleon isoscalar fit. (b) Unrestricted density. Stars mark the first admissible positive spectrum, $\varepsilon_*$. The verified envelopes in $V_f$ are narrower than $.0025$.}
\label{fig:front}
\end{figure*}
With the sign free the minimum is about 1.94 for both actions. Imposing the sign raises the minimum to $9.65$ and $7.47$ at $\varepsilon=.005$, then to $6.29$ and $4.50$ at $\varepsilon=.010$ (Fig.~\ref{fig:front}). Mixing spectra proves convexity. Enlarging each shell instead by half its own inter-action difference gives $7.22$ and $5.42$. A common bias could be larger.

The first \emph{positive spectrum} fits at $\varepsilon_*=.02173$ (Clover) or $.01815$ (Tsukuba). This is a stronger requirement than a positive density at one radius. It can be calculated directly. For $q=t_8/t_2$, $Y_i(s)=s/(s+t_i)$ one has $Y_8=\phi(Y_2)$ with $\phi(x)=x/[q-(q-1)x]$. Jensen's inequality requires
\begin{equation}
 y_8+u_8+\varepsilon\ge\phi(y_2-u_2-\varepsilon) .
\end{equation}
At equality the unique spectrum is a single atom at $s=8.42$ or $5.81\gev$. The solution also satisfies the other five intervals. The atom lacks superconvergence. At this same tolerance the infimum remains unity under that extra condition. Replace the monopole by the product with masses squared $s+\alpha/H,H$. The relative change is $t_i[\alpha/(s(s+t_i))-1]/H+O(H^{-2})$. Choose $s(s+t_2)<\alpha<s(s+t_8)$ and let $H$ grow.

Truncating the spectrum at $4(3.7259\,{\rm GeV})^2$ raises the costs at zero extra error to $25.21,19.20$, or $39.28,31.69$ with superconvergence. QCD provides no such cutoff.

\subsection{Calibration and the value of flavor data}
To calibrate $V_f$ we evaluate the narrow poles in the nucleon fits of Lin, Hammer and Mei\ss ner~\cite{LHM21Cal,LHM22Cal}, normalizing $F_1^p\pm F_1^n$ to one. A pole $a_1/(M_V^2+t)$ in a half-sum or half-difference contributes $w=2a_1/M_V^2$. Group coincident poles before taking absolute values. The eight effective isoscalar poles of Table 6 and Eqs.~(48),(49) of Ref.~\cite{LHM21Cal}, combining the $\phi$ and kaon continuum at the printed mass and dividing by the printed sum $.999991$, give $V=4.68$. For any list of isolated poles
\begin{equation}
 V\ge\sum_j|w_j|+\left|1-\sum_j w_j\right| .
\end{equation}
The first four isovector poles in that fit give $V\ge9.57$ and the first five in Table I of the ancillary tables of Ref.~\cite{LHM22Cal} give $V\ge14.55$. These partial sums can underestimate the full isovector variation, which depends on widths and the treatment of continua.

For a second scale take products of monopoles at the $\phi,\phi(1680)$ and $J/\psi,\psi(2S)$ masses, respectively~\cite{PPFang21,PPVoloshin08,KaonMass}. For masses squared $x<z$ the variation is $(z+x)/(z-x)$. At masses $(1.019,1.680,3.0969,3.686)$ GeV the disjoint spectra give $V_f=8.46$. As two poles approach each other the variation can grow without limit while the spacelike product remains smooth, so these comparisons set a scale without bounding the $\om$ spectrum.

With three strange samples one can quantify how much cancellation the spectrum would need. Take $V_C=14$ in Eq.~\eqref{eq:necessary} for illustration. For $|S_i-S_i^{\rm ref}|\le.010$ on $1,5,8$, a nonnegative density at $1\fm$ requires $V_S>68.68$ or $82.81$. With $.005$ on $3,6,8$ the costs exceed $135.93$ and $168.34$. Appendix~\ref{app:front} gives the dependence on $V_C$. Reversing $D_0$ under the moment cap and strange floor of Sec.~\ref{sec:flavor} costs $V_C>519.50$ or $630.79$ if charm density is nonnegative at just three radii.

\subsection{The pair integral and the lower cut}
For a physical conserved current, a single baryon species contributes to the vacuum polarization slope in the timelike convention as~\cite{HillPaz,BMW}
\begin{align}
 \chi_{\rm pair}&=\int_T^\infty\frac{\dd s}{12\pi^2s^2}
 \sqrt{1-x}\left(|G_M|^2+\frac{x}{2}|G_E|^2\right)
 \le\Pi'(0),\nonumber\\
 T&=4M^2,\qquad x=T/s .
 \label{eq:pair}
\end{align}
The bracket is the spin-$1/2$ pair cross-section factor~\cite{PPDenig13}. With $xG_E=G_M-(1-x)F_1$, minimizing over $G_M$ leaves $(1-x)^{5/2}|F_1|^2/(1+2x)$. Direct Cauchy--Schwarz estimation of $\int |\operatorname{Im} F_1|\dd s/s$ fails since the reciprocal weight is nonintegrable. Applying correlator positivity to a connected contraction alone would also need justification.

Below $T\simeq55.53\gev$, unitarity involves products of current and scattering amplitudes~\cite{PPOller20,PPDoring26}. In the two-kaon term the continued $K\bar K\to\om\bar\Omega_{cc}$ partial wave has no physical modulus bound there~\cite{MHD,HRM}. Even a pole approximation would require channel couplings from residues~\cite{PPHyodo21,BaekPole}. Lattice and chiral studies of the $\Omega_{cc}\bar K$ $S$ wave~\cite{Yi26,Wang26} leave the crossed $J=1$ wave undetermined. To constrain the lower cut~\cite{GG,Gub,SV} one needs the strength entering Eq.~\eqref{eq:3kern}.

Appendix~\ref{app:pair} proves that with unrestricted spectral variation, either strict sign throughout $.90$--$1.10\fm$ is possible at arbitrarily small $\chi_{\rm pair}$ even for strictly positive spatial flavor densities, exact total plateau centers and both reference flavor slopes. The examples can exceed $.0025\,e/\mathrm{fm}^2$ in magnitude across that band. Such a \emph{positive height} requires $V_C>10\,040$, since $\rho\le 2(1+V_C)\Phi_b(J)/3$ at $b=1.10\fm$.
\section{Ground-state ambiguity at one separation}
\label{sec:examples}
Each three-level example in Table~\ref{tab:examples} uses one spectrum for all seven shells, transverse transition vertices, common overlaps for both projections and unit charge. All eight miss the radial threshold. We fix $D_0$ before solving for the transitions (Appendix~\ref{sec:toyapp}).

\begin{table*}[!tbp]
\caption{Three-level examples. Residuals are maxima in displayed half-widths over 154 ratios and 14 reconstructed means. The three midpoint columns assume fixed overlaps and no thermal terms. The four charges and the margin $\mathcal X-\Xcrit$ are multiplied by $10^3$.}
\label{tab:examples}
\begin{ruledtabular}
\setlength{\tabcolsep}{4pt}
\begin{tabular}{llrrrrrrrrr}
Pair&Action&Ratios&Means&$D_0$&$12a_{\rm lat}$&$14a_{\rm lat}$&$16a_{\rm lat}$&Margin&$V_C$&$V_f$\\\hline
Matched&Clover&.764&.596&$+.300$&$-16.10$&$-14.87$&$-13.53$&$-12.89$&1198&1599\\
Matched&Clover&.767&.521&$-.300$&$-16.41$&$-15.26$&$-13.97$&$-11.12$&1010&1348\\
Matched&Tsukuba&.745&.459&$+.300$&$-10.74$&$-10.30$&$-9.63$&$-13.43$&1475&1968\\
Matched&Tsukuba&.767&.557&$-.300$&$-10.64$&$-10.28$&$-9.67$&$-11.68$&1183&1579\\
Large gaps&Clover&.987&.843&$+.829$&$-16.22$&$-12.91$&$-9.97$&$-5.21$&2.33&3.48\\
Large gaps&Clover&.989&.850&$-.543$&$-16.13$&$-13.17$&$-10.50$&$-1.33$&2.33&3.62\\
Large gaps&Tsukuba&.989&.738&$+.831$&$-10.22$&$-8.09$&$-6.19$&$-5.21$&2.33&3.48\\
Large gaps&Tsukuba&.819&.595&$-.542$&$-10.52$&$-8.62$&$-6.91$&$-1.33$&2.33&3.62
\end{tabular}
\end{ruledtabular}
\end{table*}

\paragraph{Matched moments.}
For either sign we match the central electric slopes, magnetic normalizations and magnetic slopes of Table~\ref{tab:inputs}. Both flavor densities are nonnegative and all seven strange Dirac samples lie within $.010$ of their references. We choose trial rest excitations of $.320$ and $.684$ GeV to represent a low level near the noninteracting two-pion energy and a level at the reported rest splitting. The largest residual falls below $.768$ of a bar, although the joint score depends strongly on unreported correlations (Appendix~\ref{app:cov}). The $+$ Clover midpoint corrections $(\Delta_2,\Delta_8)=(-.02810,.01878)$ give a shift $.1312$ in $8D$. These transitions suffice even though the excited parts of the rest smeared-wall and smeared-smeared correlators at time 12 are only $5.03\%$ and $1.44\%$.

The matched pole models in Table~\ref{tab:examples} exhibit large cancellations and include poles above pair threshold, whereas the continuations in Appendix~\ref{app:pair} give arbitrarily small $\chi_{\rm pair}$ with the same sampled flavor form factors, slopes and 154 ratio predictions. The continuations change the elastic vertex between samples, allowing either sign of $\rho$ throughout $.90$--$1.10\fm$ for each sign of $D_0$. Their variations can differ from the tabulated ones, subject to the lower bound in Appendix~\ref{sec:charmprice} for $D_0\ge0$.

\paragraph{Large gaps.}
The second pair removes all overlap with lower states by taking rest excitations $.720,.950$ GeV. Including motion, all dimensionless gaps exceed $.3171$. The spectra have smaller variations and much smaller moments, $B_S=.04088$ and $B_C=.02181\fm^2$ for either sign. Although each flavor density is positive, the total density at $1\fm$ is negative in all eight rows of Table~\ref{tab:examples}, including those with $D_0>0$. The rest two-point corrections at time 12 are $1.62\%$ and $.53\%$. The signed amplitudes and two-point factors fall outside the assumptions of the exclusions in Sec.~\ref{sec:reverse}.

For positive ground sign, increasing separation from 12 to 16 changes the Clover midpoint by $+.00257$ or $+.00624$, depending on the level choice. Within each pair the two signs remain close. A future comparison should test the correlated change with separation and the two-point functions, without requiring a visible zero crossing.

\subsection{Identical ratios across the radial threshold}
\label{sec:identical}
We extend the negative-$D_0$ matched row on each grid to six levels. All solutions share the two-point functions, flavor slopes, magnetic normalizations and strange form factor. The 154 predicted ratios coincide exactly and lie within $.936$ of a displayed half-width of the data centers. The 14 reconstructed means lie within $.662$.

The extended Clover solution gives $\mathcal X-\Xcrit=-.01112$. Changing the charm current and compensating with transverse transitions gives margins $-10^{-5}$ and $+.012$ on either grid. Linear interpolation preserves the data, static inputs and flavor positivity, with $D_0<0$ throughout. The threshold tests a sufficient condition. Both new solutions still give $\rho(1\fm)<-.005\,e/\mathrm{fm}^2$ since $\rho_S>.018\,e/\mathrm{fm}^2$ there and $2(1+V_C)\Phi_b(J)<.0013\,e/\mathrm{fm}^2$ bounds $4\rho_C$ from above.

For the strange shape in Appendix~\ref{sec:toyapp}, fix both reference moments and require nonnegative charm density. Within Eq.~\eqref{eq:rep} let $V_{\rm crit}$ be the infimum of $V_C$ compatible with $\mathcal X\le\Xcrit$ and the ratio intervals. The bounds are
\begin{align}
 269.15&<V_{\rm crit}<271.30 &&\text{(Clover)},\nonumber\\
 320.61&<V_{\rm crit}<324.18 &&\text{(Tsukuba)}.
 \label{eq:xprice}
\end{align}
The lower bounds use only the spectra and spatial positivity. The near-threshold solutions give the upper bounds. The $+.012$ solutions have $V_C=86.15,107.16$, respectively. The finite pole examples include masses above pair threshold. Equation~\eqref{eq:xprice} precedes any pair integral constraint. With unrestricted variation the ambiguity survives arbitrarily small total pair integral (Appendix~\ref{app:xnull}).

With nonnegative charm density, $|S_i-S_i^{\rm ref}|\le.010$ on shells 3 and 8 and both moments bounded above by their references, losing the guarantee still requires $V_C>154$ on Clover (Appendix~\ref{app:xdual}). These are substantial costs, but the published slopes give no upper limit on $V_C$. Indeed, keeping $B_C=B_C^{\rm ref}$ and the same strange tolerance, even $f_3\ge y_3-u_3$ requires $V_C>1036$. Imposing a small variation would itself force a shift from the plateau.

For the last two solutions the difference of midpoint estimates of $\mathcal X$ on Clover grows from zero at $12a_{\rm lat}$ to $.00132$ and $.00278$ at $14a_{\rm lat}$ and $16a_{\rm lat}$. These differences are specific to this pair at the reference moment.
\section{Conclusions}
On Clover, an upper limit below $\cutCl$ on the midpoint correction $\Delta_8-4\Delta_2$ establishes $D_0<0$. Equation~\eqref{eq:midnorm} gives an alternative using two-point functions and transition strengths. The Tsukuba cross-check has less than half the margin.

For nonnegative unit flavor densities, a lower limit on $\mathcal X$ above $\Xcrit$ locates negative charge in the annulus. A joint resampling analysis of shells 3 and 8 and the strange slope would retain the correlations in this test. Even exact knowledge of the ratios at one separation can leave the ground value on either side of the threshold. The pair in Sec.~\ref{sec:identical} separates at $14a_{\rm lat}$. Distinguishing it requires sensitivity to changes of order $.0013$ in the midpoint combination.

The distinction between a spatial average and a density persists even for exact elastic samples. Both local signs throughout $.90$--$1.10\fm$ remain possible with arbitrarily small pair integral in the dispersive class studied here. A pointwise determination needs additional spatial information or control of the lower cut.
\begin{acknowledgments}
The author thanks Professor Choonkyu~Lee of Seoul National University for his valuable feedback.
S.K. acknowledges support from the ANCHOR program through the Gyeongbuk ANCHOR CENTER, funded by the Ministry of Education (MOE) and Gyeongsangbuk-do, Republic of Korea (No.~\mbox{2026-ANCHOR-15-104}).
\end{acknowledgments}
\section*{Data availability}
The data supporting the findings of this study are available from the author upon reasonable request.
\appendix
\fontsize{9.25}{10.0}\selectfont
\setlength{\abovedisplayskip}{4pt plus 2pt minus 1pt}
\setlength{\belowdisplayskip}{4pt plus 2pt minus 1pt}
\section{Numerical inputs}
\label{app:inputs}
\begin{table*}[!tbp]
\caption{Total connected Sachs inputs read from the vector figures of Ref.~\cite{uspinB}, Figs.~3 and 4, version 2. Each block gives $t_i$ in $\mathrm{GeV}^2$, electric and magnetic centers, and their displayed half-widths.}
\label{tab:data}
\begin{ruledtabular}
\setlength{\tabcolsep}{2pt}
\begin{tabular}{crrrrrrrrrr}
Shell&\multicolumn{5}{c}{Clover}&\multicolumn{5}{c}{Tsukuba}\\
$i$& $t_i$& $E_i$ & $e_i$ & $G_i$ & $d_i$ & $t_i$& $E_i$ & $e_i$ & $G_i$ & $d_i$\\ \hline
1 & .18195338 & .99842021 & .00243590 & 1.49015431 & .07014583 & .18195084 & .98658512 & .00272933 & 1.54084958 & .07685346 \\
2 & .36273244 & .98225758 & .00383452 & 1.35138823 & .06245185 & .36272242 & .96116435 & .00408553 & 1.38658998 & .06764405 \\
3 & .54235963 & .95965033 & .00521227 & 1.23391434 & .05676230 & .54233737 & .93111370 & .00520991 & 1.25667471 & .06131666 \\
4 & .72085669 & .93485163 & .00596374 & 1.14423795 & .05270580 & .72081761 & .90047209 & .00578758 & 1.16207246 & .05649079 \\
5 & .89824468 & .90682580 & .00710492 & 1.05450413 & .04830242 & .89818439 & .86796816 & .00658254 & 1.06184823 & .05162066 \\
6 & 1.07454403 & .87846686 & .00834789 & .98020233 & .04469615 & 1.07445828 & .83592492 & .00746006 & .98064354 & .04768479 \\
8 & 1.42395541 & .82158237 & .01029463 & .86345266 & .03912026 & 1.42380663 & .77318486 & .00904664 & .85668121 & .04148191 

\end{tabular}
\end{ruledtabular}
\end{table*}

Table~\ref{tab:data} fixes all nonzero-transfer inputs for the spatial tests. We linearly calibrated the vector coordinates between labeled ticks and used the midpoints and half-lengths of vertical error bars. Equation~\eqref{eq:projection} gives at shell 3 $.962303\pm.005711$ and $.934272\pm.005754$. At shell 8 it gives $.822629\pm.011015$ and $.775279\pm.009860$. Throughout, the digits in Tables~\ref{tab:data} and \ref{tab:timings} specify numerical inputs. We compute derived moments and bounds from their definitions before rounding. Extra digits reproduce the calculation and do not increase the precision of the lattice data.

\begin{table*}[!tbp]
\caption{Ratios used for the joint analysis from Fig.~2 of Ref.~\cite{uspinB}. All integers, including the parenthesized half-widths, are in units of $10^{-10}$. We removed the horizontal offsets $0.1i$ in the plotted times and excluded the source label. C and T denote the two actions. The four plateau constraints use Table~\ref{tab:data}.}
\label{tab:timings}
\begin{ruledtabular}
\footnotesize
\begin{tabular}{lrrrrr}
Action&$j$&$E_2$&$M_2$&$E_8$&$M_8$\\\hline
C&1&$9809013242(27202595)$&$13328955075(691808912)$&$8319884060(76821388)$&$8993127879(461676128)$\\
C&2&$9826548245(31354897)$&$13343249356(677154230)$&$8282388115(88360691)$&$8900032620(448422817)$\\
C&3&$9839258087(37794139)$&$13352690310(693277071)$&$8280148442(112087192)$&$8848439972(456647460)$\\
C&4&$9822994938(41481118)$&$13328953312(621836650)$&$8145264564(119392620)$&$8698310399(402312127)$\\
C&5&$9814872032(47556249)$&$13461968874(604701926)$&$8066965277(130838862)$&$8619818039(382356085)$\\
C&6&$9786606042(53521661)$&$13658375567(600105471)$&$7921594274(138636245)$&$8528831755(366182013)$\\
C&7&$9744077666(60161966)$&$13858237608(609654694)$&$7739262935(149362695)$&$8397201357(358028190)$\\
C&8&$9708043174(66200418)$&$14007959052(600242407)$&$7567291041(163889701)$&$8323684242(345740071)$\\
C&9&$9639089703(66357028)$&$14165874644(542248421)$&$7272746935(155361180)$&$8168530276(303394582)$\\
C&10&$9573922013(68256249)$&$14244661190(565320011)$&$7015561054(162949896)$&$7940008976(307569301)$\\
C&11&$9474509015(67689637)$&$14113477394(543470572)$&$6663187379(152724962)$&$7437383078(282318091)$\\
\hline
T&1&$9648343730(29409409)$&$13803508790(737444820)$&$7919333687(74193870)$&$9087781518(485768128)$\\
T&2&$9640011696(32101560)$&$13746523981(740265646)$&$7833695789(77856163)$&$8947129162(484063817)$\\
T&3&$9634639188(39227576)$&$13736180549(750499650)$&$7800264295(94669375)$&$8835758656(484097153)$\\
T&4&$9594295324(47155015)$&$13702108018(679634209)$&$7609025499(114070269)$&$8637578339(430780515)$\\
T&5&$9569341504(54622318)$&$13855135849(670564103)$&$7518846444(119177826)$&$8591518669(414331440)$\\
T&6&$9532257774(62241153)$&$13897640789(642739661)$&$7390242265(131444289)$&$8366697639(382524105)$\\
T&7&$9485170135(71549182)$&$14171293821(638177811)$&$7232876640(156785119)$&$8303557832(369482000)$\\
T&8&$9438508661(78531641)$&$14382800615(642118987)$&$7073531106(168491154)$&$8244910842(363952186)$\\
T&9&$9337852761(84468185)$&$14475148114(588042736)$&$6717818511(179728489)$&$8090546685(329333138)$\\
T&10&$9247318117(89620331)$&$14508620334(608669881)$&$6413189433(197207853)$&$7796339884(326731170)$\\
T&11&$9120619364(84700873)$&$14471311503(599635059)$&$6045209662(177915203)$&$7346110676(306000380)$

\end{tabular}
\end{ruledtabular}
\end{table*}

For both currents on all shells we read the insertion data as in Table~\ref{tab:timings}. With inverse squared bars as weights, use $j=2$ through 6 for the electric data on $i\le3$ and through 5 for larger $i$. For magnetic data the upper time is 6 on shell 1 and 7 elsewhere. These averages reproduce all 28 fitted centers within $7\times10^{-9}$. We retain the plotted half-widths of the fits. At zero transfer the 22 electric centers differ from unity by less than $8\times10^{-6}$ including their half-widths. We normalize to unit charge and treat this point separately.

\subsection{Correlations implied by fitted errors}
\label{app:cov}
If resampling uses the same normalized weights $w_j$ throughout a fitted window, the individual errors $e_j$ and fitted error $e_{\rm pl}$ fix one average correlation. Let $p_j=w_je_j/\sum_k w_ke_k$ and $b=e_{\rm pl}/\sum_k w_ke_k$. For a correlation matrix $R$,
\begin{align}
 p^T R p&=b^2,\qquad
 \overline R=\frac{b^2-\sum_jp_j^2}{1-\sum_jp_j^2}.
 \label{eq:correlation}
\end{align}
Here $\overline R$ averages the off-diagonal entries with weights $p_jp_k$. On Clover its ranges are $.881$--$.945$ for electric and $.974$--$.982$ for magnetic series, on Tsukuba $.856$--$.948$ and $.979$--$.986$. For any two times $l,m$ in the window,
\begin{align}
 2p_lp_m R_{lm}\ge{}
 [b-1+p_l+p_m]_+^2-p_l^2-p_m^2 .
\end{align}
Represent $R$ by unit Gram vectors and use the triangle inequality on the other terms in their weighted sum. The error of the shell-8 electric change from time 2 to 5 is then at most $.00989$ or $.00971$, compared with changes of $-.02154$ and $-.03148$. Selection of the time window by a fit criterion and possible changes in weights on resampling preclude interpreting this as a significance test.

For a sensitivity check take independent series with $R_{jk}=r^{|j-k|}$ within each window, solving Eq.~\eqref{eq:correlation} for its own $0<r<1$. Standardize the 154 residuals per action by the displayed bars, omitting the means, and form the quadratic score $v^T R^{-1}v/154$ using the block matrix. With independent observations outside the windows, the two matched Clover examples in Table~\ref{tab:examples} score $.685,.563$ in sign order $+,-$. Extending exactly the same correlations to the full time range gives $2.055,2.986$. The corresponding Tsukuba scores change from $.956,.921$ to $2.362,2.981$. Both models of the errors reproduce every marginal and fitted variance. This illustrates why the rectangular tests cannot rank the examples by statistical plausibility.
\section{Momentum and time dependence of the bias}
\label{app:timebound}
\subsection{Eliminating two powers of the transfer}\label{app:smooth}
Let $f_i=y_i+\xi_i+\Delta(t_i)$ with $|\xi_i|\le u_i+\varepsilon$, $\Delta(0)=0$ and $\Delta'''\ge-6G$, $G\ge0$. For $i\in\{1,m,8\}$, $m=3,4,5$, choose the normalized coefficients of Sec.~\ref{sec:reverse} with the middle shell now $m$. Write $c=-\sum q_i$ and $\kappa=c\,t_1t_mt_8$. For any function $v$ the combination $cv(0)+\sum q_i v(t_i)$ is $-\kappa$ times its third divided difference at the four nodes.

For $v(t)=J_0(b\sqrt t/h)$ the combination is a weight in $[0,1]$. To see this write $\mathsf J_\nu$ for a Bessel function of order $\nu$. If $k_1 b\le2$, then $z=b\sqrt{t}/h\le5.6$ on $[0,t_8]$ and $v'''=-(b/(2h\sqrt t))^3\mathsf J_3(z)\le0$ by continuity at zero. The alternating series for $\mathsf J_3(z)/(z/2)^3$ in $z^2/4$ truncated at degree five bounds it below. Its Bernstein coefficients exceed $.0096$ on $[0,7.84]$. The upper bound follows from $J_1(b)\ge0$ and $c+q_m-q_8<.82$. For $x\ge2$, $-.404<\mathsf J_0(x)<.31$ by linear interpolation with step $.1$ to 8 (error $\le.000625$), then the decreasing Bessel envelope. Thus the weight lies between $c+.31(q_1+q_8)-.404q_m>0$ and $c+.404<.83$.

For a nonnegative ground measure, the mean value theorem applied to $\Delta$ now requires
\begin{equation}
 \varepsilon\ge\max_{m=3,4,5}
 \left[-c-\sum_i(q_i y_i+|q_i|u_i)-\kappa G\right]_+ .
 \label{eq:poly}
\end{equation}
If $|\Delta(0)|\le d$ instead, subtract $cd$ inside each bracket. For $d=0$ equality holds here. At $G=0$ the active middle shell is 5 for both plateaus. The first zero occurs with $m=3,4$, respectively, at $G=.03248648,.02020327$. For verification, take a unit point mass at the origin and $\Delta(t)=a_1t+a_2t^2-Gt^3$. At each vertex through the first zero solve
$1-y_i=\Delta(t_i)+\mathrm{sgn}(q_i)(u_i+\varepsilon)$ on the active triple. Substitution gives slack above $.00025$ on the other shells excluding ties. Interpolate the coefficients on each segment. Beyond the zero retain the last cubic. This is a test of the projected intervals, without a time evolution model.
The three-shell weights need not be positive in a periodic box. For a separate $32^3$ test, replace $J_i$ by equal shell means of $\cos(2\pi\bm n\cdot\bm x/32)$. Use shells $1,3,5,8$, signs $-,+,+,-$, the same normalization and cancellations, but allow a free constant ($c+\sum q_i>0$). Fix all five parameters by imposing weight zero at sites $(1,1,2),(2,2,2)$. On the remaining 967 ordered triples $0\le x_1\le x_2\le x_3\le16$ the weight lies between $.0000015$ and $.844$. At $G=0$ the minimum extra plateau tolerances are $.002143$ and $.001315$. A unit law on the two contact orbits realizes the bounds. Solve the four active face equations for the first mass ($.80491$ or $.86927$), the two bias coefficients and $\varepsilon$. The same weight detects negative charge in every insertion box at $\varepsilon=0$.

\subsection{Signed amplitudes}
For Eq.~\eqref{eq:norm}, absorb $c_r$ into all samples, amplitudes and constants and $|c_r|$ into their errors. Let $P_r$ be the identity on the fitted times, optionally with an additional row of the normalized weights proportional to $e_{rj}^{-2}$ on the windows in Sec.~\ref{sec:flat}. Let $v_r,b_r$ be the rescaled centers and half-widths, including the plateau if used. A dual certificate consists of real vectors $w_r$ with
\begin{equation}
 \bm 1^T w_r=-\lambda,\qquad \lambda\ge0 .
\end{equation}
Set $\lambda=0$ for the free-sign problem. With $p_r=P_r^T w_r$, bound each of
\begin{align}
 \sum_j p_{rj}(z_*z)^j,\qquad
 z_*^{12}\sum_j p_{rj}z^j
\end{align}
and their reflections $j\to12-j$ in absolute value by $R$ on $0\le z\le1$. For the mixed terms with $x\le y$ use $z=x/y$ and $y^{12}\le z_*^{12}$. Exchange $x,y$ in the other half of the square. Integration gives
\begin{equation}
 \mathcal N\ge\frac{\sum_r(w_r^Tv_r-|w_r|^Tb_r)-3\lambda/8}{R}.
 \label{eq:timedual}
\end{equation}
Indeed the constant part contributes at most $3\lambda/8$ since $\sum_r c_rG_r\ge-3/8$. This construction needs no assumptions on the number or spacing of levels above the chosen gap.

For reproduction, start at 50 equally spaced $z$ from $.005$ to 1. Maximize the numerator with $R=1$ using a linear program, splitting each weight into positive and negative parts. To obtain strict feasible upper witnesses reduce the half-widths by a relative $2\times10^{-7}$ and require $D_0\ge2\times10^{-11}$ when testing the sign. Insert interior stationary points of the four polynomials violating unity by more than $2\times10^{-9}$ until no such points are found numerically. Linear-program multipliers give the signed atoms. Feasibility of these measures is checked using the original intervals. The dual weights are tested separately after imposing their sums exactly by eliminating the first entry.

For a power polynomial $\sum_{i=0}^n a_i z^i$ the Bernstein coefficients are $\sum_{i=0}^k a_i {k\choose i}/{n\choose i}$ at index $k$. Bisect by de Casteljau subdivision until the convex hulls lie within the claimed range. For Eq.~\eqref{eq:timedual} we used $R=1.00000008$ and 170-bit ball arithmetic~\cite{Arb}. At gaps $0,.05,.10,.14324,.16,.20,.25,.3143,.40$ the verified upper and lower objectives differ by less than $2\times10^{-6}$. Zero gap denotes the closure of arbitrarily small gaps. Strict slack permits moving an endpoint mass slightly inside. 

\subsection{Independent signs on the source and sink}
\label{sec:legs}
Equation~(20) of Ref.~\cite{uspinB} fits $\Xi_{cc}^{++}$ with one signed exponential on either leg. Consider arbitrary sums with gaps at least $\delta$ and a fixed sign within each leg of each ratio. This allows eight independent signs and includes any single rate per leg. Omit mixed terms. For the four signed contributions $z_j=c_kR_{kj}\in[\ell^-_j,\ell^+_j]$ to $D_j-3/8$, denote the constants by $g_k$. With $z_*=e^{-\delta}$ the upper bounds on $g_k$ for signs $--,-+,+-,++$, respectively, are
\begin{align}
 &\frac{\ell^+_j-A_j\ell^-_1-B_j\ell^-_{11}}{1-A_j-B_j},\qquad
 \frac{\ell^+_j-z_*^{j-1}\ell^-_1}{1-z_*^{j-1}},\nonumber\\
 &\frac{\ell^+_j-z_*^{11-j}\ell^-_{11}}{1-z_*^{11-j}},\qquad \ell^+_j .
 \label{eq:legsigns}
\end{align}
The first uses Eq.~\eqref{eq:bridge}. For $-+$ we have $z_j-g_k\ge z_*^{j-1}(z_1-g_k)$, and reflection gives $+-$.

The critical lower gaps lie in $[.22919733,.22919734]$ and $[.29594055,.29594056]$. At either endpoint, in channels $2M,8E,8M$ use $j=(7,7,6)$ or $(8,4,6)$. The first bound is largest and attained at rate $\delta$ on both legs with $z_1=\ell^-_1$, $z_{11}=\ell^-_{11}$ and $z_j=\ell^+_j$.

In $2E$ fit $g-uz_*^{j-1}+v b^{11-j}$ to $\ell^-_1,\ell^+_3,\ell^-_9,\ell^+_{11}$ at the indicated times. Solve the first, second and last equations linearly, then bisect on $.05<b^2<.25$ for the third. One obtains $u,v>0$ and $b\simeq.38732,.43725$. All four fits satisfy the other intervals and means. The three competing sign choices give smaller bounds at $j=3$. For $-+$ use $P(t)=w_1+w_3t+w_9t^4+w_{11}t^5$ with $P(1)=1$, a root at $z_*^2$ and a double root at $b^{-2}$. The coefficients have signs $-,+,-,+$. Descartes' rule excludes further positive roots, so $P(x^2)\le0$ and $x^{10}P(x^{-2})\ge0$ for $0<x\le z_*$. Hence $g\le\sum_j w_jz_j$ with equality in the fit. The maximum $3/8+\sum_k g_k$ crosses zero within each bracket and decreases to $-.00784,-.00118$ at $.3143$ (use $j=(7,7,7)$ or $(8,6,6)$). The feasible sets are nested in the gap floor.

Now allow arbitrary signed mixed terms at $\delta=.3143$. Write $m$ for their total absolute amplitude in the four signed channels. Each upper bound above uses weights $w_j$ of unit sum. The degree-11 Bernstein coefficients of $\sum_jw_jt^j$ and $\sum_jw_jt^{12-j}$ on $[0,1]$ lie between $-.440$ and $.792$ except the final coefficient 1. Thus $|\sum_jw_jx^jy^{12-j}|\le z_*^{12}$ by factoring out $\max(x,y)^{12}$. The maximum $D_0$ increases by precisely $mz_*^{12}$. Equality follows by adding $-mz_*^{12}$ at $x=y=z_*$ in one channel and raising its constant by the same magnitude. Thus reversal requires $m>.34057$ or $m>.05137$, respectively.
\section{Radial certificates}\label{app:rings}
\subsection{Distributions without a moment bound}
Use rings at $(.15,.16,1.71,1.72,2.53,4.76,4.77)\fm$ or $(.16,.17,1.72,1.73,2.54,4.70,4.71)\fm$, respectively. Solving $\sum_j w_j J_i(b_j)=y_i$ gives positive weights of total $m=1.083$ or $1.059$. Subtract $m-1$ times the invisible convolution in Sec.~\ref{sec:window}, moving it beyond any chosen disk. For disjoint supports take $\mu_C=(3\mu^++\eta_0)/4$, $\mu_S=3\mu^-+\eta_0$ with $\eta_0$ any positive measure of mass $4-3m$.

\subsection{Matching distributions}
\begin{table*}[!tbp]
\caption{Certificates for Eq.~\eqref{eq:general}. The first four rows apply to the open annulus. The last two use the wider endpoints of the half-width brackets in Table~\ref{tab:best}. The radii $x,z$ specify the charm and outermost strange rings in fm.}
\label{tab:raddual}
\begin{ruledtabular}
\footnotesize
\setlength{\tabcolsep}{3pt}
\begin{tabular}{llrrrrrrrr}
Action&Shells&$c$&$q_2$&$q_3$&$q_8$&$\eta_0$&$\eta_2$&$x$&$z$\\ \hline
C&3,8&.4148950638&0&$-.7056757493$&.2943242507&.0035435683&.0859392741&.1761024198&2.3521670561\\
T&3,8&.4148756028&0&$-.7056666236$&.2943333764&.0035423584&.0859365968&.1760966101&2.3522562828\\
C&2,3,8&.4238153484&$-.0483256457$&$-.6618070203$&.2898673340&.0035500194&.0846171235&.1764628801&2.3391648167\\
T&2,3,8&.4237905550&$-.0482966774$&$-.6618241873$&.2898791353&.0035488286&.0846150092&.1764570880&2.3392715661\\
C&Band&.5343785254&$-.6675488593$&$-.0973311231$&.2351200176&.0046185706&.2412765541&\multicolumn{2}{c}{Dual only}\\
T&Band&.4141433305&$-.0705734174$&$-.6327365192$&.2966900634&.0078152551&.0809487206&\multicolumn{2}{c}{Dual only}
\end{tabular}
\end{ruledtabular}
\end{table*}
To reproduce the search one can maximize Eq.~\eqref{eq:margin} on a radial grid with split positive and negative coefficients. For the continuum check use interval arithmetic and $|J_0''|\le1/2$ from angular averaging. Split $[0,5]$ at the two boundaries and bisect recursively. For Table~\ref{tab:raddual} the second derivatives of $p,\eta-p$ are bounded by 20. Stop when both endpoints have positive margins exceeding $20\ell^2/8$ on each cell of length $\ell$. Test $p\ge0$ everywhere and $\eta-p\ge0$ outside, $\eta-p+1\ge0$ inside. The same test with 18 applies to Eq.~\eqref{eq:p}. Beyond 5 the decreasing envelope $(J_0^2+J_1^2)^{1/2}$ bounds each oscillation, since the derivative of its square is $-2J_1^2/x$. At 5 the sum of absolute envelope contributions is smaller than $c$ and $\eta(5)>c+\sum|q_i|$.

For each annulus row set $\mu_C=\delta_x$, $\mu_S=3\sum n_j\delta_{r_j}$, with $r=(0,.30,1.65,z)$ for a triple and $(0,.30,z)$ for a pair. Solve for $n_j$ and $\varepsilon$ from
\begin{align}
 \sum n_j&=1/3,\qquad\sum n_jr_j^2=B/3,\nonumber\\
 \tfrac43 J_i(x)-\sum n_j J_i(r_j)
 &=y_i+\operatorname{sgn}(q_i)(u_i+\varepsilon)
 \label{eq:radprimal}
\end{align}
on the active shells. All masses are positive. The triple solution also satisfies the four unused intervals. All these tests and the $5\times10^{-9}$ objective gaps hold at the endpoints of the quoted $B$ ranges, so affinity extends them to the full segments. The three-shell bounds $L_*,U_*$ at the reference moments can be rounded out to
\begin{align}
 & [.00832099142119,.00832099503944],\nonumber\\
 & [.00250766950191,.00250767316477] .
\end{align}
\paragraph{Least negative charge.}
Let $m(\epsilon)$ be the infimum of the negative charge in the open annulus, in units of $e$, for the seven plateau intervals at the reference moment. Let $L_*,U_*$ bracket the critical extra half-width. The same interpolation test gives $p(b)-\eta_0-\eta_2b^2\le M$ inside, with $M=0.67684348$ (Clover) or $0.67680881$ (Tsukuba). Integrating against the negative part gives
\begin{equation}
 \frac{(L_*-\epsilon)_+}{M}\le m(\epsilon)
 \le m_0(1-\epsilon/U_*)_+ .
 \label{eq:minus_band}
\end{equation}
For the upper bound at zero extra error add one negative ring at $1.067200084$ or $1.067232767$ fm, respectively. For Tsukuba only, move the positive and outermost rings to $0.176485$ and $2.339510$ fm. Normalization, the second moment and the same three active faces determine five positive weights. All remaining intervals hold. The interior weights are below $m_0=0.01229382473957$ and $0.00370514370038$, respectively. Mixing each law with its zero-interior-charge competitor at $U_*$ proves the upper bound. Checking the gap at $0$ and $L_*$ bounds it uniformly by $6.5\times10^{-9}$.

\begin{table*}[!tbp]
\caption{Explicit laws after omitting one shell, or at the smaller endpoint of a symmetric width bracket. With $\mu=\alpha^+-\alpha^-$, take $\mu_C=3\alpha^+/4,\mu_S=3\alpha^-$. Radii are in fm. We give the first positive weight and the interior negative weights. Obtain the missing weights by $\int\dd\alpha^+=4/3$, $\int\dd\alpha^-=1/3$ and $\int b^2\dd\alpha^-=B_S^{\rm ref}/3$.}
\label{tab:omit}
\begin{ruledtabular}
\footnotesize
\begin{tabular}{llrllll}
Action& Omit&Extra error&Positive radii&First weight&Negative radii&Interior weights\\ \hline
C&2&.00804&.175&$4/3$&0,.30,2.339,2.340&.27445373,.00182044\\
C&3&.00669&.169&$4/3$&0,.30,1.65,2.132&.22209564,.01315100\\
C&8&.00350&.152&$4/3$&0,.30,1.65,2.541&.15498600,.01286345\\
T&2&.00223&.175&$4/3$&0,.30,2.330,2.331&.19062931,.00729913\\
T&3&.00127&.175&$4/3$&0,.30,1.65,2.151,2.152&.17372345,.01187726,.00034994\\
T&8&0&.160,1.937&1.331943&0,.30,1.65,2.582&.108441,.012814\\
C&Band&0&.192,.1925&1.18090022&0,.4059,1.5941&.22785192\\
T&Band&0&.212,.2125&.25226176&.3464,1.6536,2.331&.00980392
\end{tabular}
\end{ruledtabular}
\end{table*}

For Table~\ref{tab:omit} direct Bessel evaluation puts all retained samples inside their boxes. Any different pair must omit 3 or 8. Any different triple must omit 2, 3 or 8. The added errors in those rows are smaller than the respective lower bounds for the best sets. The last two rows satisfy all seven constraints with no negative mass in the smaller open bands. For the larger bands the final rows of Table~\ref{tab:raddual} give strictly positive margins, above $7.1\times10^{-6}$ and $1.7\times10^{-7}$, respectively.

For Eq.~\eqref{eq:curve} take $q_2=-.029184492$,
$q_8=[t_3+q_2(t_3-t_2)]/(t_8+t_3)$, $q_3=q_8-1-q_2$, $c=1-2q_8$ and $(\eta_0,\eta_2)=(.017411412,.088308692)$. The upper test for $p-\eta$ takes 99 cells. For $k_3 b\ge2$ the bounds in Appendix~\ref{app:smooth} give $p>.09$. Below this point $p$ is a positive sum of second divided differences on $0,t_i,t_8$ ($i=2,3$). Their sign follows from $\mathsf J_2(z)/(z/2)^2\ge1/2-z^2/24>0$ for $0<z\le3.3$. Equation~\eqref{eq:margin} gives $L=.00304970313$ and $\sum q_i t_i^2/2=.1724064853$ in GeV units. For $|\Delta(0)|\le d$ add $cd$ on the left of Eq.~\eqref{eq:curve}.

Use $x=0$, $r=(.30,1.65,2.355423128)$. Solve the active faces as above adding $\Delta(t)=a_1t+Kt^2/2$ to the centers. Set either $K$ or $\varepsilon$ to zero and solve for $a_1$, the other intercept and three masses. The two $(\varepsilon,K)$ are $(.00304970373,0)$ and $(0,.01768903136)$. All masses are positive and unused shells have slack above $.0014$. Mixing attains the intermediate line $L-K\sum q_i t_i^2/2$ (unrounded) within $7\times10^{-10}$ in $\varepsilon$. For Tsukuba the same radii with $n_2=.00941,n_3=.00105$, $a_1=.31528$ suffice at $\varepsilon=K=0$.

As a recoil check hold the Clover Sachs intervals fixed, take $M=3.726\pm.012$, $a_{\rm lat}^{-1}=2.176\pm.031$ GeV~\cite{uspinB,uspinPACS} independently, and recompute $t_i=2M(\sqrt{M^2+i(2\pi/L)^2}-M)$ and $q_8,q_3,c$. With $(\eta_0,\eta_2)=(.0183,.1015)$ and $B\le.201$ the sufficient condition becomes $\varepsilon+.183\,\mathrm{GeV}^4 K<.00155$. Indeed $3.6793<k_3<3.7849$ in inverse fm and $.27306<q_8<.27328$ by monotonicity in $a_{\rm lat}^{-1}/M$ of $t_i/t_3$. At $x=k_3 b$ bound $p$ above by setting $q_8=.27306$, $k_2/k_3=.81781$, $k_8/k_3=1.62030$ and adding $x(.00005|q_2|+.00043q_8)$ by $|J_0'|\le1$. Use $b\ge x/3.7849$ in $\eta$. The endpoint test on $[0,15]$ with curvature bound 2 split at $.30(3.7849)$ and $1.65(3.6793)$ takes 35 cells. Beyond 15 use $\eta>c+1$.

\subsection{A sharp charm bound}\label{app:charm}
Set $W=W_\infty$ and solve Eq.~\eqref{eq:two} by bracketing $W(r)-r^2d_s/(4B_c)$ on $[.21,.85]$. A root suffices. Use 105 bisections and
\begin{align}
 \lambda_i&=\frac{rJ_i'(r)/2-J_i(r)+1}{rW'(r)/2-W(r)},\nonumber\\
 \alpha_i&=[1-J_i(r)+\lambda_i W(r)]/r^2 .
\end{align}
Let $F$ be the first line of Eq.~\eqref{eq:tangent} moved to the left. For its Bessel coefficients $a_j$ use $M_3=\sum|a_j|k_j^3$ and $M_2=2\alpha_i+\sum|a_j|k_j^2/2$. At both double zeros $t=0,r$, $F''(t)>0$ by direct substitution. On $|b-t|<F''(t)/(2M_3)$ the curvature stays positive, since $|F'''|\le M_3$. Outside these neighborhoods the same bisection and endpoint test on $[0,5]$ with curvature bound $M_2$ gives strict positivity. Beyond 5 use $25\alpha_i>2+\lambda_i$. This check works also at the stated enlarged caps.

The strange floor is attainable even for a positive law with all seven strange samples within $.010$ of their references. Use rings at $(.01,.47,.79,1.41,2.47)$ fm or $(.01,.47,.79,1.51,2.55)$ fm, respectively. Solve for five masses by normalization, the reference second moment and shifts $(.010,-.010,-.010)$ on shells $(2,6,8)$. All weights are positive and the four remaining shifts are smaller than $.010$ in absolute value.

The minimizing charm law includes a point at zero. The same infima apply if one requires smooth, rapidly decreasing spatial laws. Convolve the two rings in Eq.~\eqref{eq:two} with a narrow planar Gaussian. Adjust $u,r$ to restore the second moment and $D_C$. At zero variance the Jacobian is $2ur[rW'(r)/2-W(r)]\ne0$, so the implicit function theorem applies. The seven samples approach their minima as the variance vanishes. This argument imposes no timelike analyticity.
\section{Spectral checks}
\subsection{Three-shell bounds and the seven-shell optimum}
\label{app:front}
\begin{table*}[!tbp]
\caption{Coefficients and contact masses squared ($\mathrm{GeV}^2$) for Eqs.~\eqref{eq:direct} and \eqref{eq:fltrade}, using $r=1+10^{-8}$. The first contact is always at $a$. The columns $s_2,s_3,s_4$ give the next three. The last contact is a limit at infinity.}
\label{tab:frontdual}
\begin{ruledtabular}
\footnotesize
\setlength{\tabcolsep}{2.6pt}
\begin{tabular}{lrrrrrrr}
Case&$q_1$&$q_4$&$q_8$&$\lambda$&$s_2$&$s_3$&$s_4$\\\hline
C $V_f$ & 661.35024314670 & $-752.96988338704$ & 201.46464492454 & 109.84500468419 & 1.22555680400 & 2.43477742043 & 7.95432052535 \\
T $V_f$ & 661.35204886121 & $-752.99089521495$ & 201.47895598849 & 109.84010963475 & 1.22555738008 & 2.43478463390 & 7.95442549044 \\
C $\kappa{=}1$ & 593.65055878802 & $-716.43364727721$ & 217.19609066843 & 92.91300217924 & 1.23794654424 & 2.55438933144 & 11.20237415380 \\
T $\kappa{=}1$ & 593.65041391416 & $-716.45852451943$ & 217.21566802525 & 92.90755741999 & 1.23794775765 & 2.55440366114 & 11.20276326505 \\
C $\kappa{=}.2$ & 563.98478528187 & $-696.60695105269$ & 220.44273250743 & 85.92056673660 & 1.24417525527 & 2.61944915525 & 16.13697358554 \\
T $\kappa{=}.2$ & 563.98247722462 & $-696.63158269320$ & 220.46377900223 & 85.91467353366 & 1.24417709075 & 2.61947079535 & 16.13839265545 

\end{tabular}
\end{ruledtabular}
\end{table*}

Table~\ref{tab:frontdual} uses alternating contacts at $a,s_2,s_3,s_4$ with stationarity at the three interior points. The target values for $\mathcal R$ are $0,-2,0,-2$ for $V_f$. For the two flavor criteria they are $c_S+1,c_S-1,c_S+1,c_S-1$. We verify the rounded coefficients directly.

Let $p=\log(s/a)$, $y=\sqrt s/h$ at $1\fm$. Let $R(y)=K_1(y)/K_0(y)$. With derivatives in $p$,
\begin{align}
 g'''=g\left[1+y^2-yR(y)(3/2+y^2/8)\right].
\end{align}
Its magnitude is below 60. For instance $g\le(y/y_0)^2e^{y_0-y}$ with $y_0=\sqrt a/h$ from the integral representation of $K_0$. In the integral representation of $K_0$ the difference $R-1$ is the mean of $v=\cosh u-1$ with weight $v^{-1/2}e^{-yv}(2+v)^{-1/2}$. Removing the last decreasing factor raises the mean to $1/(2y)$. Use this bound and maximize each monomial times the exponential separately. Also $|Z_t'''|\le1$, using $Z_t'''=Z_t(-v+6v^2-6v^3)$, $v=s/(s+t)$. Hence $|\mathcal R'''|<9000$ for all rows.

Use ball arithmetic at 145 bits on $0\le\log(s/a)\le2.5$ and $0\le\log(s/J)\le12$. Bisect until endpoint margins exceed $(|\mathcal R''_{\rm left}|+9000\ell)\ell^2/8$ on each cell. For $s>J e^{12}$ the rational part of $\mathcal R$ is negative, since its numerator over the common denominator has negative coefficients in $s-10$. The sum of absolute terms including $\lambda g$ is below $.09$ there by monotonicity. These tests cover the full half-line. Above $J$ the tighter charm interval implies the strange one.

For the matching upper bound on $V_f$, use the five squared masses $(a,s_2,s_3,s_4,10^{12})$ in $\mathrm{GeV}^2$. Solve the five linear conditions consisting of normalization, the three values
\begin{equation}
 f(t_i)=y_i-\operatorname{sgn}(q_i)(l_i-10^{-11}),
\end{equation}
and $\int g\,\dd\sigma_f=10^{-10}/3$. For the flavor versions use the first four masses for $S$ and the last two for $C$, with the two normalizations and the same constraints on $f$. The very large last mass implements the limiting atom for these bounded kernels. At each vertex of the tolerance triangle the remaining four shells are strictly inside their intervals. The total-current signs alternate starting negative. The flavor signs alternate starting positive in each separate spectrum. The feasible objective exceeds its lower bound by less than $2\times10^{-6}$. Affine interpolation extends feasibility and the error bound throughout the triangle. For $V_f$ one can equivalently split the weight at $s_4$ into two pieces of the same sign. Strict slack permits a compensating pair of atoms for each normalized spectrum at still higher masses to enforce superconvergence with an arbitrarily small increase in the objective. The upper construction does not impose flavor density positivity.

\begin{table*}[!tbp]
\caption{Three strange samples. The first and second pairs of rows refer to shells $(1,5,8)$ and $(3,6,8)$, respectively. Entries define the residual $\mathcal R$ in Eq.~\eqref{eq:3kern} with the indicated index sets.}
\label{tab:threeS}
\begin{ruledtabular}
\small
\begin{tabular}{llrrrrr}
Action&Shells&$q_{i_1}$&$q_{i_2}$&$q_{i_3}$&$\lambda$&$c$\\\hline
C & 1,5,8 & 635.88244 & $-910.16089$ & 393.23446 & 118.95601 & $-1$ \\
T & 1,5,8 & 635.87568 & $-910.18412$ & 393.25704 & 118.94860 & $-1$ \\
C & 3,6,8 & 4050.96538 & $-8430.80106$ & 4650.76068 & 270.77549 & $-.85048$ \\
T & 3,6,8 & 4050.25723 & $-8429.57549$ & 4650.17060 & 270.70331 & $-.85097$
\end{tabular}
\end{ruledtabular}
\end{table*}
For the separate strange estimates, the coefficients in Table~\ref{tab:threeS} give $|\mathcal R-c|\le1.002$ on $s\ge a$. In $p=\log(s/a)$, $g''=g(1+y^2/4-yR)$ lies between 0 and 9 since $y\ge4.94$ and $g\le(y/y_0)^2e^{y_0-y}$. Apply the endpoint test with curvature bound $\sum_i |q_i|+9\lambda$ on $0\le\log(s/a)\le24$, then use the sum of absolute terms at the endpoint for the tail. Equations~\eqref{eq:necessary} and \eqref{eq:3kern} give
\begin{align}
 1.002 V_S+\lambda \mathcal U_{1\fm} \ge {}&
 \sum_i\frac{a+t_i}{t_i}\left[q_i(1-S_i^{\rm ref})-|q_i|\zeta\right]-c .
 \nonumber
\end{align}
No saturation is asserted for the three strange samples.

\begin{table}[!tbp]
\caption{Dual coefficients, reference inputs (rounded) and necessary charm variation.}
\label{tab:charmprice}
\begin{ruledtabular}
\begin{tabular}{crr}
Quantity & Clover & Tsukuba\\ \hline
$c$ & .432712 & .432654\\
$k$ & $-999.698622$ & $-1000.008878$\\
$L$ & 230.312422 & 230.360938\\
$w_1$ & 5.703928 & 5.703764\\
$w_2$ & 127.805469 & 127.800739\\
$w_3$ & 391.930414 & 391.918655\\
$B_C^{\rm ref}$ (fm$^2$) & .0583828423 & .0609142776\\
$D_S^{\rm ref}-.050/8$ & .0714342991 & .0760777455\\
$V_C$ & $>519.50$ & $>630.79$
\end{tabular}
\end{ruledtabular}
\end{table}
\subsection{Enclosing the extended tolerance curves}
For Fig.~\ref{fig:front} and the finite cutoffs we use all seven transfers. In the notation $Y_i(s)=s/(s+t_i)$ the dual test is
\begin{align}
 P&=c+\sum_i v_i(Y_i-1)+\lambda g_{1\fm}+\omega s,\nonumber\\
 |P|&\le 1.000008,\qquad \lambda\ge0.
\end{align}
Set $\omega=0$ except when the first moment is constrained at finite cutoff, and set $\lambda=0$ if the sign is free. Integration gives a lower bound
\begin{equation}
 \frac{c+\sum_i[v_i(y_i-1)-|v_i|l_i]}{1.000008}\le V_f.
\end{equation}
Use 1301 uniform points in $z=a/s$ between $10^{-12}$ (or $a/s_{\max}$) and 1. Solve the finite linear program with a $5\times10^{-9}$ inward margin on each sample and the normalized sign constraint if present. Subdivide the cells adjacent to nonzero weights into tenths and solve again. Enforce any finite cutoff exactly. Adjust the last primal weight for normalization, and for superconvergence adjust the first and last by equal opposite amounts. Check all intervals, the sign if imposed, and the sum of absolute weights by 144-bit ball arithmetic.

For the continuous dual check use $x=\sqrt a(1\fm)/h$, $y=x/\sqrt z$, and $g=g_{1\fm}$. Then
\begin{equation}
 g''(z)=\frac g{z^2}\left[2+\frac{y^2}4-\frac{3yR(y)}2\right].
\end{equation}
The inequalities $g\le e^{x-y}/z$ and $R(y)<1+1/(2y)$ give $|g''|<50$ by maximizing each $y^n e^{-y}$ at $\max(x,n)$. On a cell starting at $z_l$ use the curvature bound
\begin{equation}
 50\lambda+2\sum_i|v_i|(t_i/a)^2+2|\omega|a/z_l^3,
\end{equation}
omitting the last term for $\omega=0$. Bisect in $z$ until endpoint magnitudes plus the curvature bound times the squared width divided by eight are below $1.000008$. Include zero in the unbounded case by continuity.

Start at $10^3\varepsilon=0,.45,1,2,5,10,15,20,22$. Between consecutive knots a mixture of primal measures supplies an upper chord. The larger of the two affine dual bounds supplies a lower envelope. The largest gap occurs at an endpoint or the intersection. Refine near the intersection until the verified gap is below $.0025$ everywhere. With the sign constrained we used 63 knots for Clover and 57 for Tsukuba. With the sign free we used 16 and 19. At all discrete tests the gap was below $.0015$. At zero additional error the tighter brackets from Table~\ref{tab:frontdual} are $[22.5568843,22.5568847]$ and $[16.8873664,16.8873667]$ for the sign constraint.

\subsection{Spectral variation required for a reversal}
\label{sec:charmprice}
Use $J$ from Sec.~\ref{sec:gap} and
$C(t)=\int_J^\infty s/(s+t)\,d\sigma_C(s)$ with unit signed mass. Put $u=\sqrt{s/J}$, $\xi_i=r_i\sqrt J/h$ for $r_i=(.022,.072,.180)$ fm, and
\begin{align}
 d(s)&=\tfrac18[4t_2/(s+t_2)-t_8/(s+t_8)],\nonumber\\
 P(u)&=c+k/u^2+10^3 Ld(s)
 +\sum_i w_i u^2\frac{K_0(\xi_i u)}{K_0(\xi_i)} .
\end{align}
Each Bessel kernel integrates to a positive multiple of the charm density at $r_i$. Assuming nonnegativity there, $|P|\le1$ implies
\begin{equation}
 V_C\ge c+kJ B_C/(4h^2)+10^3 L D_C .
\end{equation}
Here $B_C=4h^2\int d\sigma_C/s$. For $D_0=(4D_C-D_S)/3\ge0$, replace $D_C$ by $D_S/4$. Allowing $.010$ shifts in each strange reference sample on shells 2 and 8 lowers the reference $D_S$ by at most $.050/8$. With $B_C$ at most its reference value this gives Table~\ref{tab:charmprice}.

Bisect the seven dyadic intervals spanning $[1,128]$ until the larger endpoint modulus plus $\ell^2\sup |P''|/8$ is below one for interval width $\ell$. Use interval arithmetic, monotonicity of $K_0,K_1$, and
$(u^2 K_0(\xi u))''=(2+\xi^2u^2)K_0(\xi u)-3\xi uK_1(\xi u)$.
At 160 bits both checks take 195 final cells. For $u\ge128$, $K_0(\xi u)/K_0(\xi)\le e^{-\xi(u-1)}$ and $0<d(s)<t_2/(2s)$ give $0<P<.70$.

\subsection{Variation for the radial test}
\label{app:xdual}
Set $x=J/s=u^{-2}$, $m=JB_C/(4h^2)$ and
\begin{align}
 P(x)&=\frac{1.0549}{1+t_3x/J}-\frac{.44}{1+t_8x/J},\nonumber\\
 L(x)&=P(0)+[P(1)-P(0)]x .
\end{align}
If $\mathcal X\le\Xcrit$, the integral of $P$ against $\sigma_C$ is at most
\begin{equation*}
 F=\tfrac14[3(\Xcrit+.043 B_S)+1.0549 S_3-.44 S_8]
\end{equation*}
with moments numerical in $\mathrm{fm}^2$. Use
\begin{align}
 Y(u)&=c+kx-\gamma[P(x)-L(x)]\nonumber\\
 &\quad+\sum_j w_j u^2 K_0(z_j u).
\end{align}
For $\gamma,w_j>0$, $\rho_C(hz_j/\sqrt J)\ge0$ and $|Y|\le R$, integration gives
\begin{equation}
 R V_C\ge c+km+\gamma[L(m)-F].
 \label{eq:xdual}
\end{equation}
The affine $L$ also applies at $m>1$ for a signed spectrum.

\begin{table*}[!tbp]
\caption{Coefficients in Eq.~\eqref{eq:xdual} for the reference moments and the strange shape in Appendix~\ref{sec:toyapp}. The uniform bound is $R=1.0002$.}
\label{tab:xdual}
\begin{ruledtabular}
\small
\setlength{\tabcolsep}{3pt}
\begin{tabular}{lrrrrrrrrr}
Action&$c$&$k$&$\gamma$&$z_1$&$z_2$&$z_3$&$w_1$&$w_2$&$w_3$\\\hline
Clover&.8442276&$-222.287709$&39375.504&.187447&.854724&2.456792&.19792706&67.195800&2851.029596\\
Tsukuba&.9921869&$-269.041006$&45487.373&.227337&.911658&2.533903&.46049633&98.417524&3693.306205
\end{tabular}
\end{ruledtabular}
\end{table*}
For Table~\ref{tab:xdual} the right side divided by $R$ exceeds $269.156,320.613$, respectively. For the wider strange intervals use $z=(.7,2.2)$, $R=1.007$, $c=1$ and $(k,\gamma,w_1,w_2)=(-111.75,23720,17.69,1120.9)$. Maximize $F$ at the upper $S_3$ and lower $S_8$ edges. Both moment coefficients in the bound are negative. For the shell-3 comparison take $P=-1/(1+t_3x/J)$, $F=-[3(y_3-u_3)+S_3^{\rm ref}-.010]/4$ and replace the tuple by $(-87.29,29342,12.452,885.695)$. The charm moment coefficient is now positive.

We varied the radii in a discrete linear program. Check as in Appendix~\ref{sec:charmprice}, bisecting dyadic intervals out to $u=512$ with the rational second derivative enclosed directly. Beyond this point use $|P-L|\le .01x$ from $|P''(x)|<.02$, and monotonicity of the Bessel terms.

\subsection{Either local sign at exact samples}
\label{app:pair}
Fix the seven total Sachs centers in Table~\ref{tab:data} and both flavors' static values and slopes in Table~\ref{tab:inputs}. In Eq.~\eqref{eq:rep} with no common variation ceiling, even requiring $\rho_C,\rho_S>0$ everywhere, $\inf\chi_{\rm pair}=0$ for either strict sign of $\rho$ throughout $I=[.90,1.10]\fm$. 

\paragraph{Positive interpolation.}
Use six charm and five strange rings off $I$, in order (fm),
\begin{align*}
 {\rm Cl}:\quad &(.11,.15,.29,2.43,2.78,3.15),\\
               &(.01,.80,1.50,1.67,3.89),\\
 {\rm Ts}:\quad &(.04,.15,.43,2.53,3.16,3.30),\\
               &(.01,.89,1.51,1.93,3.88).
\end{align*}
Solve for the eleven masses using rows $(4J_i/3,-J_i/3)$ with targets $y_i$, and $1,b^2$ per flavor with targets $1,B_A^{\rm ref}$ from Eq.~\eqref{eq:moment}. Absolute determinants exceed $.000029,.00117$, respectively.

The same claim holds if we replace the plateau centers by the \emph{individual} flavor samples of any matched row in Table~\ref{tab:examples}. Solve separately with rows $1,b^2,J_i$ and the elastic inputs of Appendix~\ref{sec:toyapp}. On both grids for both signs of $D_0$ take
\begin{align*}
 C:\ &(.02,.17,.36,.53,.60,.87,1.11,1.15,1.32),\\
 S:\ &(.16,.42,.74,.80,1.20,1.72,1.98,2.06,2.62).
\end{align*}
Absolute determinants exceed $1.86\times10^{-25},6.38\times10^{-9}$.

To set a total height $r$ on $I$ in $e/\mathrm{fm}^2$, subtract from the targets the contributions of constant density $3r/4$ in charm if $r>0$, or $-3r$ in strange otherwise, restricted to $I$. Use $\int bJ_i\,\dd b=b\mathsf J_1(k_i b)/k_i$. At 192 bits all ring masses exceed $1.3\times10^{-5}$ for $r=0,\pm.0025$ at the plateau centers, and $5.9\times10^{-7}$ for $r=0,+.000007,-.0015$ in the matched cases. By continuity one may slightly increase $|r|$, taper the constant smoothly just outside $I$, thicken the rings into smooth bumps off $I$ and readjust their masses.

Include also a small background $G(t)=\alpha vw/[(t+v)(t+w)]$ in each flavor, subtracting its contribution before solving, with $s_A<v<w<d^2<u<T$, $d=4$ GeV. Its density is proportional to $K_0(\sqrt v b/h)-K_0(\sqrt w b/h)$, positive even at zero by continuity. Choose $\alpha>0$ small enough to retain the increased margin on $I$. Denote the transform of all smooth compact parts by $F_{\rm cpt}(t)$.

\paragraph{Simultaneous continuation.}
The bump transform is entire in $t=\bm q\cdot\bm q$ by the Bessel series. On $|\operatorname{Im}\bm q|\le d$ it decreases faster than any inverse power by repeated integration by parts with the planar Laplacian. This tube maps onto
\begin{equation}
 \operatorname{Re} t\ge(\operatorname{Im}t)^2/(4d^2)-d^2 .
\end{equation}
Indeed $(\sqrt t,0)$ suffices. Under $z=t/(u+t)$ the closed region including infinity is a closed Jordan domain. Its union with the production segment $[1,T/(T-u)]$ has connected complement since the segment meets the domain only at $1$.

On the domain prescribe $F_{\rm cpt}/(1-z)^2$ and on the segment $-G(-s)\phi_R(s)/(1-z)^2$, $t=-s$. Use a continuous cutoff equal to one through $R>T$ and zero beyond $2R$. Both prescriptions vanish at $z=1$. Mergelyan's theorem~\cite{Merg} gives uniform real-coefficient polynomial approximants $p$ by conjugation symmetry. Interpolate exactly at zero through first order and at each $z_i=t_i/(u+t_i)$ by first subtracting the degree-eight Hermite interpolant and approximating the continuous remainder divided by $z^2\prod_i(z-z_i)$.

Set $F_1^A=G+(1-z)^2p(z)$. For $F_2^A=(1-z)^3p_2(z)$ impose the remaining magnetic inputs via $G_M^A=F_1^A+F_2^A$, using the matched magnetic samples in the second case or any compatible flavor split in the first. Approximate zero on the segment with these same interpolation nodes. Subtract and divide as above, now approximating only on the segment, which contains no node.

To split the poles multiply each polynomial term including its prefactor by $\prod_{j=1}^N[(t+u)/(t+u_j)]$ with distinct $u_j$ close to $u$ and $N\ge3+\max(8,\deg p,\deg p_2)$. Recompute the Hermite term for the target divided by this factor, differentiating the quotient at zero. At fixed $N$ both changes vanish uniformly as $u_j\to u$. Partial fractions give finite signed spectra with simple poles below $T$, $F_1^A=O(t^{-2})$ and $F_2^A=O(t^{-3})$.

For uniform error $\eta$ after splitting, the tube error in $F_1^A-G-F_{\rm cpt}$ is bounded by $\eta u^2/(u-d^2+|\operatorname{Re}\bm q|^2)^2$. Shift the inverse Fourier contour by $id$ along the damping direction. The density error is bounded by
\begin{equation}
 \frac{\eta u^2 e^{-db/h}}{4\pi h^2(u-d^2)} .
\end{equation}
The slower background tail $b^{-1/2}e^{-\sqrt v b/h}$ preserves strict flavor positivity for sufficiently small $\eta$, and the sign margin on $I$ persists. On the production segment both Sachs functions are $O((\eta+{\bf1}_{s>R})s^{-2})$. Sending $\eta$ to zero and $R$ to infinity proves the claim.

One can smooth the pole measures by averaging over small disjoint intervals of their positions with smooth weights, readjusting the ring solution and interpolation continuously. All strict margins persist locally and the linear data remain exact. The construction leaves the strength on the lower cut uncontrolled and imposes no coupled-channel dynamics there.
\section{Construction and checks of the ratios}\label{sec:toyapp}
\subsection{Elastic functions}
In GeV units let $Y_x(t)=x/(x+t)$ and $Y[{\cal P}]=\prod_{x\in{\cal P}}Y_x(t)$. In the matched pair put
\begin{equation}
 S=Y_{1.30}Y_{(B_S/(4h^2)-1/1.30)^{-1}},\quad C=\sum_{j=1}^8 w_jY_{s_j},
\end{equation}
using the reference moments and squared masses $s_j=(J,11.25,17.3,33,72,165,420,1000)$. Given the final four weights in Table~\ref{tab:tail}, solve for the first four from unit normalization, $\sum s_jw_j=0$, $\sum w_j/s_j=B_C/(4h^2)$ and $4D_C=D_S\pm.0009$. This fixes $D_0$ exactly. $V_S$ is $4.34$ and $5.88$ on the two grids.

\begin{table}[!tbp]
\caption{Final four matched charm weights in units of $10^{-9}$.}
\label{tab:tail}
\begin{ruledtabular}
\footnotesize
\setlength{\tabcolsep}{1.9pt}
\begin{tabular}{lrrrr}
Case & $w_5$ & $w_6$ & $w_7$ & $w_8$\\\hline
C$+$&59998151137&$-26361947334$&10292631432&$-2176928299$\\
C$-$&40819182843&$-15733816032$&6203083599&$-1402383109$\\
T$+$&85629881932&$-38493662610$&13777483367&$-2677354471$\\
T$-$&55757733751&$-23850720331$&9341726142&$-2001060741$
\end{tabular}
\end{ruledtabular}
\end{table}

The strange density is a convolution of positive Yukawa kernels. To check the charm density put $q_j=\sqrt{s_j}/h$, $v=\log(b/\mathrm{fm})$, and bound $\sum w_js_j K_0(q_je^v)$ for $-16\le v\le0$. The second derivative in $v$ of each Bessel term without its coefficient is $q_j^2e^{2v}K_0(q_je^v)$. Enclose it using monotonicity and bisect unit cells until both endpoint values of the sum exceed the interpolation error bound. The four tests require at most 129 accepted cells. Below the interval the logarithm cancels. The remainder $K_0(x)+\log(x/2)+\gamma_E$ increases from zero since $xK_1(x)$ decreases from unity. Bounding negative remainders at $q_8 e^{-16}$ leaves a positive lower limit. Above $b=1\fm$, divide by the first kernel and use $K_0(q_j b)/K_0(q_1 b)\le e^{-(q_j-q_1)b}$ on negative terms.

For the matched ground magnetic functions define $\ell_A=R_M^A/(12h^2)$ and $\mathcal P=\{10,12,18,32,64\}$. Set
\begin{align}
 M_S&=\frac{g_S}{(1+.78t)[1+(2\ell_S-.78)t]},\nonumber\\
 M_C&=g_C Y[{\cal P}]
 \left[\frac{1}{Y[{\cal P}](1+\ell_C t)^2}\right]_{\le3}.\label{eq:xmag}
\end{align}
The brackets truncate the Taylor series at zero after the cubic. Use $G_M^A=A+(M_A-A)[1-t^2/((100+t)(200+t))]$ and $G_M=(4G_M^C-G_M^S)/3$. This preserves the magnetic intercepts and slopes and gives $G_M^A-A=O(t^{-3})$.

For the large-gap pair take $G_M=1.68Y_3Y_{5.5}$ and
\begin{align}
 C&=Y_{10}Y_{25},\quad S_+=Y_4Y_{80},\nonumber\\
 S_-&=(1+.8t)Y_1Y_{20}Y_{80}.
\end{align}
The large-gap example only tests finite transfers. Replacing its ground $G_M$ by $f+(G_M-f)[1-t^2/((100+t)(200+t))]$ enforces $F_2=O(t^{-3})$ with all residuals still below $.989$ bars. The unmodified excited diagonal vertices below are effective matrix elements. The residues of $S_-$ are positive at the first two masses and negative at the last. Since the first spectral moment vanishes, monotonicity of $K_0$ proves positive density. The other two densities are positive by convolution.

\begin{table*}[!t]
\caption{Matched transition coefficients in Eq.~\eqref{eq:toybasis}, multiplied by $10^6$. Each group lists the constant, linear and quadratic terms.}
\label{tab:toycoef}
\begin{ruledtabular}
\footnotesize
\setlength{\tabcolsep}{2.2pt}
\begin{tabular}{lrrrrrrrrrrrr}
Case&\multicolumn{3}{c}{$d_{01}$}&\multicolumn{3}{c}{$P_{01}$}&\multicolumn{3}{c}{$d_{02}$}&\multicolumn{3}{c}{$P_{02}$}\\\hline
C $+$&384463&$-108084$&$-191952$&49190&217997&$-266388$&$-981767$&$-478870$&154604&$-586704$&$-229323$&1000000\\
C $-$&402720&$-87611$&$-201686$&$-365490$&$-227947$&401361&$-1000000$&$-457360$&195739&531536&$-33938$&$-265687$\\
T $+$&202719&$-192299$&$-253904$&71699&377065&$-199168$&$-912570$&$-269049$&336307&$-223547$&$-303985$&687281\\
T $-$&219011&$-158090$&$-210640$&$-259149$&74040&760411&$-940457$&$-337391$&269783&366579&$-560023$&$-610900$
\end{tabular}
\end{ruledtabular}
\end{table*}
\begin{table*}[!tbp]
\caption{Large-gap examples (L). Each row specifies the transition $ir$ and gives $10^6 z_k$ for $k=0,1,2,3$ in order, separately for the two vertex functions.}
\label{tab:high}
\begin{ruledtabular}
\footnotesize
\begin{tabular}{lllrrrr@{\quad}rrrr}
Case&Action&$ir$&\multicolumn{4}{c}{$d_{ir}$}&\multicolumn{4}{c}{$P_{ir}$}\\\hline
$\mathrm L+$&C&$01$&$-391714$&$-1197384$&$-426261$&$-121485$&5087&1866480&168159&$-2000000$\\
$\mathrm L+$&C&$02$&852342&1792115&730225&105330&$-608763$&$-1829923$&1437194&1956854\\
$\mathrm L-$&C&$01$&$-35702$&$-827946$&$-431927$&$-171842$&$-221491$&1309802&$-150353$&$-2000000$\\
$\mathrm L-$&C&$02$&233891&1298385&744770&150446&$-235039$&$-967086$&1914482&2000000\\
$\mathrm L+$&T&$01$&$-883864$&$-1145652$&$-553095$&$-673936$&307701&2000000&286021&$-1672538$\\
$\mathrm L+$&T&$02$&1413189&2000000&1478118&739292&$-860598$&$-2000000$&1545791&2000000\\
$\mathrm L-$&T&$01$&$-533905$&$-886081$&$-517950$&$-499474$&$-40241$&710959&$-41636$&$-1200832$\\
$\mathrm L-$&T&$02$&808189&1408095&1041468&475185&68271&109018&2000000&1631096
\end{tabular}
\end{ruledtabular}
\end{table*}
\subsection{Source, wall and transition vertices}
Take $N=12$, $m_i=M+(0,.320,.684)_i$ for $i=0,1,2$, $p^2=|\bm p|^2=t(1+t/(4M^2))$, $E_i=\sqrt{m_i^2+p^2}$ and $\delta_i(p)=(E_i-E_0)/2.176$. If the common mass offset $\eta$ of a spatially unresolved interaction~\cite{Baek2026JSPC} extends to all levels, it cancels at rest but gives $\partial_\eta(E_i-E_0)|_{\eta=0}=m_i/E_i-M/E_0$ at fixed $p$. The reconstructed $p^2$ agrees with the nominal value to $6\times10^{-5}$ in relative terms. For the matched case the reduced smeared and wall overlaps are
\begin{align}
 u(p)&=(1,.28677e^{-.07454p^2},.12390e^{-1.91029p^2}),\nonumber\\
 v&=(1,.99326,.53678).
\end{align}
For the large gaps replace $.320,.684$ by $.720,.950$ and take
\begin{align}
 u(p)&=(1,.51003e^{-.19214p^2},.28199e^{-.46191p^2}),\nonumber\\
 v&=(1,1.55500,.85178).
\end{align}
The overlaps include the external projection factors at the interpolators. With the ground exponential and amplitude removed, the smeared-smeared and smeared-wall two-point functions are
\begin{align}
 A_p(k)&=\sum_i u_i(p)^2e^{-\delta_i(p)k},\nonumber\\
 C_{\rm sw}(k)&=\sum_i v_i u_i(0)e^{-\delta_i(0)k}.
\end{align}
For a source of momentum $\bm p$ and a rest sink use the smearing assignment of Eq.~(19) of Ref.~\cite{CanWall} in the ratio of Ref.~\cite{uspinB}. With $\mathcal J_{ir}^{E,M}=\mathcal E_{ir},\mathcal M_{ir}$ and $\nu=E,M$ this gives
\begin{align}
 W_j&=\frac1{C_{\rm sw}(N)}
 \sqrt{\frac{A_p(N-j)A_0(j)A_0(N)}
 {A_0(N-j)A_p(j)A_p(N)}} ,\nonumber\\
 R_\nu(j)&=W_j\sum_{i,r}v_i u_r(p)\,
 e^{-\delta_i(0)(N-j)-\delta_r(p)j}\mathcal J_{ir}^\nu.
 \label{eq:toy}
\end{align}
We use the displayed integer $j$ for both components, without link offsets, backward propagation or separate renormalization factors.

For a transition $r\to i$ use Minkowski $q=(m_i-E_r,-\bm p)$ and $t_{ir}=-q^2$. With $m_{ir}=m_i+m_r$ our vertex for $i\ne r$ is
\begin{align}
 \Gamma^\mu_{ir}&=(t_{ir}\gamma^\mu+q^\mu\not\!q)d_{ir}
 +\frac{i\sigma^{\mu\nu}q_\nu}{m_{ir}}P_{ir}.
 \label{eq:toyvertex}
\end{align}
Here $\not\!q=\gamma^\nu q_\nu$. The two real functions are symmetric in the level labels at fixed argument. The opposite directions generally evaluate them at different $t_{ir}$. The vertex is transverse without a kinematic pole. For the matched pair
\begin{equation}
 t_{ir}=2m_i(E_r-m_r)-(m_i-m_r)^2\ge-.684^2,
\end{equation}
and the large-gap bound is $-.950^2$. Both lie above the transition poles. Set $d_{12}=P_{12}=0$. For $01,02$ in the matched case each function at $t=t_{ir}$ is
\begin{equation}
 Y[\{2,3,5,8,15\}]\sum_{k=0}^2 z_k(t-.65)^k .
 \label{eq:toybasis}
\end{equation}
Table~\ref{tab:toycoef} gives the triples, in GeV units with $d$ of dimension $-2$ and $P$ dimensionless.

Set $a_r=\sqrt{(E_r+m_r)/(2E_r)}$, $g_r=a_r/a_0$ and $c_r=(E_0+M)/(E_r+m_r)$. Between a rest spinor and an incoming spinor proportional to $(\chi,\bm\sigma\cdot\bm p\,\chi/(E_r+m_r))$, the temporal and transverse spin projections divided by the elastic kinematic factors give
\begin{align}
 \mathcal E_{ir}&=g_r(E_r-m_r)(m_{ir}d_{ir}-P_{ir}/m_{ir}),\nonumber\\
 \mathcal M_{ir}&=g_rc_r(t_{ir}d_{ir}+P_{ir}) .
\end{align}
For $i=r$ use the usual elastic vertex with $\tau_r=t_{rr}/(4m_r^2)$,
\begin{align}
 \mathcal E_{rr}&=g_r[(1+\tau_r)F_{1,r}-\tau_rG_{M,r}],\nonumber\\
 \mathcal M_{rr}&=g_rc_r G_{M,r}.
\end{align}
At the corresponding $t_{rr}$ use the ground functions above and $F_{1,r}=Y_3Y_{12}$, $G_{M,r}=1.6F_{1,r}$ for $r>0$. At $p=0$ only diagonal electric terms survive. Their sum cancels $C_{\rm sw}(N)$ and $R_E(j)=1$ identically. For the large gaps include an additional factor $Y_{30}$ in Eq.~\eqref{eq:toybasis} and raise the degree to three (Table~\ref{tab:high}).

At fixed overlaps we minimized the largest residual in displayed bars over the ratios and means, varying the overlaps in an outer search. Coefficient limits in GeV units were 1 and 2, respectively. We checked the resulting integers with 160-bit ball arithmetic.

\subsection{A current change invisible at fixed separation}
\label{app:xnull}
Extend the matched negative-$D_0$ example by three trial levels with rest increments $.312,.445,.780$ GeV, $u_i(p)=.01$ and $v_i=2$. Use the same excited diagonal functions and start with all new transitions zero.

\begin{table*}[!tbp]
\caption{Charm spectra for the two alternative currents in Sec.~\ref{sec:identical}. The three weights are inputs. The last columns give the resulting variation and the broad charge.}
\label{tab:xspectra}
\begin{ruledtabular}
\small
\begin{tabular}{lrrrrrr}
Action&$\mathcal X-\Xcrit$&$w_5$&$w_6$&$w_7$&$V_C$&$10^3D_0$\\\hline
Clover&$-.00001$&7.4635674724&$-1.1732166888$&.0302889811&271.297&$-4.035$\\
Clover&$+.012$&$-2.9722856442$&.5592410942&$-.0331854030$&86.153&$-8.029$\\
Tsukuba&$-.00001$&10.0262352049&$-1.8906570299$&.0962819782&324.178&$-4.226$\\
Tsukuba&$+.012$&$-2.5362365172$&.4651569541&$-.0209822844$&107.162&$-8.223$
\end{tabular}
\end{ruledtabular}
\end{table*}
Replace $C$ by a sum of seven $w_jY_{s_j}$ with squared masses $(J,12,22,52.5,148,500,2000)$ on Clover and $(J,12,21.5,49.7,135,426,1660)$ on Tsukuba. Solve for the first four weights as in Appendix~\ref{sec:toyapp}, replacing the $D_0$ condition by the margin in Table~\ref{tab:xspectra}. The density check takes at most 85 cells, retaining all negative terms for both tails. Keep $M_C$ fixed in Eq.~\eqref{eq:xmag}. Thus $\delta G_M=\delta f\,t^2/[(100+t)(200+t)]$, and both magnetic inputs at the origin are preserved.

For each nonzero momentum let $\alpha=(i,r)$ run over the eleven ordered pairs
\begin{equation*}
 01,\ 02,\ 10,\ 20,\ 30,\ 31,\ 40,\ 41,\ 42,\ 50,\ 51 .
\end{equation*}
In Eq.~\eqref{eq:toy} their multipliers apart from $W_j$ are $Z_\alpha z_\alpha^j$, where
\begin{align}
 Z_\alpha&=v_i u_r(p)e^{-12\delta_i(0)},\quad
 z_\alpha=e^{\delta_i(0)-\delta_r(p)},\nonumber\\
 a_\alpha&=\frac1{z_\alpha}\prod_{\beta\ne\alpha}
 \frac{1-z_\beta}{z_\alpha-z_\beta}.
\end{align}
The nodes differ by more than $.00425$ on each shell. Interpolating $z^{j-1}$ at unity gives $\sum a_\alpha z_\alpha^j=1$ for $1\le j\le11$. For either Sachs projection change the excited entries by
\begin{equation}
 \delta\mathcal J_{ir}^\nu=-a_\alpha\,\delta\mathcal J_{00}^\nu/Z_\alpha .
 \label{eq:xmask}
\end{equation}
This cancels the elastic shift exactly. Changing the separation changes $Z_\alpha$.

The map from $(d_{ir},P_{ir})$ to the two projections has determinant $g_r^2 c_r(E_r-m_r)(m_{ir}^2+t_{ir})/m_{ir}>0$. For each unordered pair interpolate both directions with the same two functions, prescribing zero changes for unlisted reverse entries. Their distinct arguments differ by more than $.000718\gev$. For example, interpolate each change divided by $\prod_{n=2}^{17}Y_n(t)$ with a polynomial of degree at most 13 and restore the product. Transversality and unit charge at zero momentum persist. At the sampled points the changes from the starting vertices obey $|\delta d|<.806\ {\rm GeV}^{-2}$ and $|\delta P|<1.149$. These bounds apply only at the sampled arguments. We checked the ratios and densities at 160 bits.

The total pair integral can also be made arbitrarily small at fixed $S(t)$. Truncate each strictly positive charm density smoothly at small and large $b$, and add the small positive background of Appendix~\ref{app:pair}. Restore unit mass, second moment and seven samples by adjusting nine smooth bumps on a compact interior interval. The functions $1,b^2,J_i$ are independent there by the Bessel series and the Vandermonde determinant in $t_i$. Hence the bumps can be chosen with an invertible moment matrix. Arbitrarily small truncation and background errors require arbitrarily small adjustments, preserving positivity. In the continuation of Appendix~\ref{app:pair} prescribe $[S(-s)/4-G(-s)]\phi_R(s)/(1-z)^2$ on the production segment for charm. This cancels the strange contribution in $f$ there up to the cutoff and approximation errors. Interpolate the Pauli functions as before. All elastic inputs to Eq.~\eqref{eq:toy} persist, though the new $V_C$ need not obey the constructive upper bounds.
\section{A check with a finite operator basis}
\label{app:basis}
Assume positive transfer operators $\mathcal T_i$ scaled to unit largest eigenvalue, with isolated ground vectors $g_i$ of compatible phases ($i=0$ at rest). For the Dirac current $\mathcal J_i$ put $B_i=\mathcal T_0\mathcal J_i\mathcal T_i$. Then $f_i=\langle g_0|B_i|g_i\rangle$. Orthonormalize the trial source and wall spaces using their two-point matrices as in variational analyses~\cite{Bulava12,Hackett25}. Write $P_i,P_v$ for their projectors, $Q=1-P$ on each leg and $u_i,v$ for the normalized projections of $g_i,g_0$.

For time shifts $Z$ of one operator with nonzero ground overlap, $u_i\propto Z(Z^\dagger Z)^{-1}\bm1$, since $Z^\dagger g_i$ is constant. For a lower gap $\delta$,
\begin{equation}
 \|Q_i g_i\|^2\le d_i^2=
 \frac{1-\langle u_i|\mathcal T_i^2|u_i\rangle}{1-e^{-2\delta}} .
\end{equation}
This follows by bounding each excited eigenvalue of $\mathcal T_i$ by $e^{-\delta}$. Define $d_v$ likewise and $c=\sqrt{1-d^2}$ when $d\le1$. Set
\begin{align}
 y_i&=v^\dagger B_i u_i,\quad
 E_i=d_i a_i+d_v b_i+d_i d_v \Lambda,\nonumber\\
 a_i&=\|Q_i B_i^\dagger v\|,\qquad b_i=\|Q_v B_i u_i\|.
\end{align}
If $\Lambda\ge\max_i\|Q_vB_iQ_i\|$, expanding the two omitted components and applying Cauchy--Schwarz gives, for $y_i>0$ and $4c_2 y_2>y_8$,
\begin{equation}
 8D_0\le 3-c_v(4c_2 y_2-y_8)+4E_2+E_8.
 \label{eq:basis}
\end{equation}
For example, $a_i^2=\|B_i^\dagger v\|^2-\|P_i B_i^\dagger v\|^2$. The first strength uses a four-point function with two transfer steps between currents~\cite{Liang26}. The second uses the measured three-point matrix. With only two- and three-point functions, a bound $\Lambda\ge\max_i\|B_i\|$ permits replacing that first strength by $\Lambda^2$, and similarly for $b_i$. A projected singular value is a lower bound on the full norm.

The distinction between spectroscopy and current matrix elements also arises in $\Xi_c$--$\Xi_c'$ mixing~\cite{KimNamBaek}. Here even the residual strengths leave the last block free. If both omitted ground components are nonzero, let $h_v,h_i$ be their unit directions. Adding $t|h_v\rangle\langle h_i|$ to $B_i$ leaves the trial matrix and both residual strengths unchanged. It moves $f_i$ by $t\|Q_v g_0\|\|Q_i g_i\|$. Thus a projected basis alone cannot certify a bound. Propagate energy errors through $\mathcal T$.

For the negative large-gap models and $\delta=.3143$, use $\mathcal T^{6,7}$ on each leg (separations 14--16). With four-point strengths, Eq.~\eqref{eq:basis} certifies a negative sign for $\Lambda<2.575,7.175$, respectively. Both omitted norms are below $.371$. At $\Lambda=.38$ the upper bounds on $D_0$ are $-.000101,-.000313$. Raising all three deficits $1-\langle\mathcal T^2\rangle$ equally with other inputs fixed erases the sign at $2.12\times10^{-6},1.06\times10^{-5}$.

Without four-point inputs the critical full norms are $.988,.967$, below the model values $1.076,1.121$. Using $\mathcal T^{5,6}(\mathcal T-z)$ with $z=\exp(-.710/2.176)$ raises these thresholds to $1.303,1.346$ at separations 12--16. This filter places a zero 10 MeV from the first excitation. The Gram condition numbers reach $1.83\times10^6$. For a norm cap of $1.13$ the deficit tolerances fall to $7.48\times10^{-8},9.17\times10^{-8}$. Data applications require the matrix covariances.

\onecolumngrid
\clearpage
\section*{Declaration of generative AI and AI-assisted technologies\texorpdfstring{\\}{ }in the manuscript preparation process}
During the preparation of this work, the author used Claude Sonnet 5 (Anthropic) to edit the text, including subheadings, in Sections I and VI and Appendices B, C, and D.
The author also used the tool to resolve naming conflicts among parameters and reorganize the notation.
The author reviewed and edited the output as needed and takes full responsibility for the content of the published article.

\twocolumngrid
\renewcommand{\bibfont}{\fontsize{8.5}{8.88}\selectfont}
\end{document}